\documentclass[12pt]{article}

\usepackage[english]{babel}

\usepackage{authblk}

\usepackage{amsmath}
\usepackage{graphicx}
\usepackage[colorlinks=true, allcolors=blue]{hyperref}

\usepackage{adjustbox}
\usepackage{graphicx}
\usepackage{tcolorbox}
\usepackage{graphicx}
\usepackage{empheq}

\usepackage{tikz}
\usetikzlibrary{math} 
\usepackage{import}
\usepackage{float}
\usepackage{xcolor}
\usepackage{amsmath}
\usepackage{multirow}
\usepackage{amsmath,amsfonts,amssymb,amsthm}
\usepackage{mathtools}
\usepackage[linesnumbered,ruled]{algorithm2e}
\usepackage{mathtools}
\usepackage[super]{nth}
\usepackage{caption}
\usepackage{subcaption}
\usepackage{graphicx}
\usepackage{wrapfig}
\usepackage{verbatim} 
\usepackage{longtable}
\usepackage{array}
\usepackage{supertabular}
\usepackage{longtable}
\usepackage{tabularx}
\usepackage{multirow}
\usepackage{colortbl}
\usepackage{fancyhdr}
\usepackage{xcolor}
\usepackage{pgfplots, pgfplotstable}

\usepackage{multido}
\usepackage{calc}
\usepackage{fp}
\usepackage{xifthen}
\usepackage{xargs}
\usepackage{etoolbox}
\DeclareMathAlphabet{\mathpzc}{OT1}{pzc}{m}{it}
\usepackage{breakcites} 
\usepackage[utf8]{inputenc}
\usepackage{helvet}
\usepackage{geometry}

\usepackage{amssymb}
\usepackage{enumitem}
\usepackage{tabularx}
\usepackage{xcolor}
\usepackage[absolute,overlay]{textpos}
\usepackage{graphicx}
\usepackage{lipsum}
\usepackage{caption}
\usepackage{multicol}
\usepackage{hyperref}
\usepackage{afterpage}
\usepackage{setspace}
\usepackage{pgffor}
\usepackage{parskip}

\usepackage{algpseudocode}

\pgfplotsset{compat=1.18}

\definecolor{qqwwtt}{rgb}{0.,0.4,0.2}     
\definecolor{ccqqqq}{rgb}{0.8,0.,0.}      
\definecolor{qqttzz}{rgb}{0.,0.2,0.6}     

\newcommand{\discrS}[1]{{#1}^{h}}

\newcommand{\eps}{\varepsilon}

\newcommand{\sol}{s}
\newcommand{\utest}{v}
\newcommand{\NLfunc}{\mathcal{J}}
\newcommand{\Ngamma}{\gamma_{s}}
\newcommand{\Nbeta}{\beta_{s}}
\newcommand{\Acc}{\mathcal{L}}
\newcommand{\Ii}{\ell}

\newcommand{\Su}{\mathcal{U}} 
\newcommand{\SuS}{\Su^S}  

\newcommand{\BLnot}[1]{\mathpzc{#1}}
\newcommand{\rcr}{\BLnot{R}}

\newcommand{\tensd}[1]{\mathbb{{#1}}}
\newcommand{\Tanop}{\tensd{T}_{op}}

\newcommand{\Hooke}{\tensd{K}}

\newcommand{\Damp}{\tensd{D}}

\newcommand{\SufemS}{\Su_h^S}

\newcommand{\nS}{n_S}

\newcommand{\dt}{\Delta t} %

\newcommand{\RnS}{\R^{\nS}}

\newcommand{\SDR}{ \SDvect{R} } 

\newcommand{\R}{\mathbb{R}} 

\newcommand{\DS}{\mathrm{\Omega}}             

\newcommand{\PGDm}{m} 

\newcommand{\com}{,} 
\newcommand{\dotp}{\cdot} 

\newcommand{\p}{\hspace{0.5mm}} 

\newcommand{\vect}[1]{\underline{{#1}}} 

\newcommand{\ctens}[1]{\underline{\underline{{#1}}}} 

\newcommand{\SDvect}[1]{%
            \underline{\boldsymbol{
                {#1}
            }}
}

\newcommand{\SDtens}[1]{%
            \underline{\underline{\boldsymbol{
                {#1}
            }}}
}
 
\newcommand{\normi}[1]{\left\|{#1}\right\|}

\title{The Nodal Energy Conserving Sampling and Weighting: A minimally intrusive hyper-reduction technique for the acceleration of nonlinear solvers}

\author[1]{Sebastian Rodriguez}
\author[1]{Alain El Hajj}
\author[2]{Jerome Tomezyk}
\author[2]{Joel Mouterde}
\author[3]{Charbel Farhat}
\author[1,4]{Francisco Chinesta}

\affil[1]{PIMM Laboratory,
Arts et Métiers Institute of Technology, Paris, France.}

\affil[2]{Department of Research and
Development Engineering, SKF
Magnetic Mechatronic,
Saint-Marcel, France.}

\affil[3]{Department of Aeronautics and Astronautics Stanford University 450 Jane Stanford Way, Stanford, USA}

\affil[4]{CNRS@CREATE LTD,
1 Create Way, \#08-01 CREATE Tower, Singapore.}

\begin{document}

\maketitle

\begin{abstract}

Solving nonlinear dynamics problems in solid mechanics can be computationally expensive due to multiple factors such as the degree of material nonlinearity, the high number of spatial Degrees of Freedom (DoFs) and the number of time steps considered in time. Model-order reduction and Hyper-reduction techniques emerge as a possibility to decrease this cost. Among which Energy Conserving Sampling and Weighting (ECSW) is known for accelerating solvers by approximating the reduced operators using only few elements, ensuring physical properties. However, ECSW when used along FEM solvers requires building dedicated elemental operators for its application, making it highly intrusive. From the above, the present work proposes a new variant of ECSW in which DoFs, rather than elements, are sampled, making it possible to construct the hyper-reduction operators in a minimally intrusive manner. However, this nodal variant of ECSW requires additional constraints to preserve the Lagrangian structure, which are derived in the present work. The proposed method is herein referred to as Nodal Energy-Conserving Sampling and Weighting (NECSW). The performance of the proposed hyper-reduction technique is demonstrated through its application to a 3D elastoplasticity problem, where only 1.37\% of the DoFs (387 out of 28413) are sampled. NECSW reduces the solution time from 440~s (full-order model) to 7.41~s, i.e. a speedup of approximately $59\times$ with respect to the full-order model and $14\times$ with respect to the standard POD-ROM solver, while keeping the reconstruction error of the reduced operators within a prescribed tolerance.

\end{abstract}

\textbf{Keywords}: Hyper-reduction, model-order reduction, nonlinear solver, nodal work quadrature, minimally intrusive hyper-reduction technique.

\section{Introduction}

The design of engineering structures when facing nonlinear material behaviors, fatigue loads, or when dealing with large structures can be a very numerically demanding process due to its computational resolution expenses. This limitation is exacerbated when parameterized analyses are required. These numerical expenses comes principally from the complexity and richness of the numerical models needed to be solved to gives representative response of the real structure. 

In this context, different strategies dedicated for the reduction of computational costs propose the use of an ingredient referred to as \emph{model-order reduction} (MOR). The main idea is to exploit the redundancy of information contained in the solution to propose a numerically efficient resolution of the problem. When using MOR techniques, the solution is approached by a sum of $\PGDm$ terms called the rank of the approximation where each of the terms is a product of functions of separate variables.

Different model reduction techniques exist, one can mention for instance the \emph{Proper Orthogonal Decomposition} (POD) known also as Karhunen-Loève decomposition (KLD) \cite{karhunen1946spektraltheorie,KOSAMBI,loeve1948fonctions,OBUKHOV}, the  \emph{Certified Reduced Basis Method} (CRBM) \cite{maday2002priori,prud2002reliable,grepl2005reduced,prud2002mathematical,quarteroni2011certified,veys2014framework} and the \emph{Proper Generalized Decomposition} (PGD) \cite{ladeveze1985famille,chinesta2010recent,ammar2010convergence,ammar2012proper}. These techniques allows to reduce the computational time for the resolution of linear problems, however its use have also been extended to nonlinear solvers, where MOR techniques are applied in their linearization step. Many works for the optimization of time-incremental nonlinear solvers by the use of POD have been proposed in \cite{lieu2006reduced,amsallem2008interpolation,carlberg2011efficient,amsallem2012nonlinear}, which are based on Newton algorithms, while non time-incremental solvers using the PGD have also been proposed, here we find its implementation in the context of the LATIN method \cite{ladeveze1985famille,ladeveze1999nonlinear,neron2015time,vitse2019dealing}, or in \cite{hammoud2014reduced,bergheau2016proper,nasri2018proper,shirafkan2020quasistatic,arjoune2022non,PASQUALE202375,rodriguez2024time} using a fixed-point linearization technique between space and time.

In the present paper, POD is used to obtain the reduced basis of the solution and a Newton algorithm is used for the resolution of the nonlinear problem for each time step incrementally. In this context, the discretized equations to be solved are reduced in dimensions by projecting the reduced basis onto the system of equations, a procedure denoted Galerkin projection. In which the unknowns to be computed are now the reduced variables whose dimension is much smaller than the original system.

However, the use of MOR techniques is not enough to ensure a fast resolution of the problem. This is mainly due to the high computational cost involved in the evaluation of the nonlinear constitutive relations of the material under consideration or any other nonlinear source. This cost comes from the evaluation of the nonlinear behavior at each iteration of the Newton solver. A cost that drastically increases when dealing with large number of Degrees of Freedoms (DoFs) in the spatial and temporal domains.

To overcome this limitation, different strategies have been proposed. These can be arrange into two groups, the \textbf{\emph{approximate then project}} and  \textbf{\emph{project then approximate}} techniques. In the first one, one find for instance the Discrete Empirical Interpolation Method (DEIM) \cite{chaturantabut2010nonlinear,drmac2018discrete,negri2015efficient,peherstorfer2020stability} or the Gappy POD method \cite{everson1995karhunen}, in which the principal idea is to compute, during an offline stage, a reduced basis for the nonlinear forces arising in the Newton solver. During the subsequent online stage, the nonlinear forces are evaluated only on a small subset of spatial Dofs or so called \textit{magic points}, and the force field over the entire domain is reconstructed using the previously computed reduced basis.

On the other hand, we have the \emph{project then approximate} methods, where we find the \textit{Empirical Cubature Method} (ECM) \cite{de2023hyper,golub2009matrices,hernandez2024cecm,hernandez2017dimensional} and the \emph{Energy Conserving Sampling and Weighing} (ECSW) \cite{amsallem2012nonlinear,amsallem2015fast,carlberg2011efficient,chapman2017accelerated,farhat2014dimensional,farhat2015structure,farhat2020computational,grimberg2021mesh}. These methods, as the name of their classification tells us, corresponds to the approximation of the reduced operators produced by the projection of the POD solution's basis onto the discretized equations to be solved by using a small subset Gauss points (ECM) or finite elements (ECSW) of the underlying finite element mesh.

However, these formulations are highly intrusive with respect to the underlying solver, as they require access to Gauss-point evaluations or element-level operators extracted from the FEM solver, making them difficult to implement and apply in practice. To overcome this limitation, we explore a nodal variant of ECSW, referred here to as Nodal-ECSW (NECSW) throughout this work to clearly distinguish it from the classical element-based ECSW formulation for FEM solvers.

Unlike the element-based ECSW and ECM approaches, NECSW adopts a different perspective by introducing a quadrature rule at the nodal level, more specifically, at the level of the degrees of freedom (DoFs), based on their contributions to the system's internal energy. This nodal-level quadrature enables the approximation of the operators governing the reduced-order problem without requiring access to Gauss-point evaluations or element-level operators from the FEM solver.

However, performing quadrature at the DoF level inherently sacrifices one of the key properties of ECSW, namely, the preservation of the underlying Lagrangian structure. To overcome this limitation, the NECSW formulation developed in this work explicitly incorporates the main mathematical requirements needed to ensure that the resulting reduced-order operators retain this structure. In this way, NECSW preserves essential properties, including numerical stability and the underlying Lagrangian structure, while remaining straightforward to implement and minimally intrusive with respect to the existing FEM solver. Consequently, NECSW provides a practical alternative to classical hyper-reduction techniques, requiring only minimal modifications to the existing FEM implementation.


This paper is structured as follows: Section \ref{sec:ref_prob} introduces the reference problem, which consists of a general nonlinear FEM solver. Section \ref{sec:NNsolver_MOR} presents the nonlinear resolution strategy using model-order reduction and presents clearly why hyper-reduction techniques are needed to really reduce the computational costs. The following Section \ref{sec:NECSW} presents the proposed NECSW hyper-reduction method that allows to drastically decrease the computational expenses for the resolution of the nonlinear problem when using MOR techniques. Later Section \ref{sec:Num_results} presents a numerical example showing the application of the hyper-reduced technique for the resolution of a 3D solid mechanics problem while considering an elasto-plasticity behavior. Section \ref{sec:discussion} discusses the obtained results. Finally, Section \ref{sec:conclusions} provides conclusions and perspectives.

\section{General framework for the incremental resolution of nonlinear solid mechanics problems}\label{sec:ref_prob}

In this section we recall the principles of a nonlinear solver when solving nonlinear problems where the nonlinearity comes from the material behavior. However, the application of the proposed hyper-reduction technique remains general and can used too for geometric nonlinearities too.

Lets consider a classic incremental strategy for which a solution $\sol_{k} = \lbrace\vect{u}_{k},\ctens{\varepsilon}_{k},\ctens{\sigma}_{k} \rbrace$ is computed at time step $t_{k}$ and where the solution $\sol_{k+1} = \lbrace \vect{u}_{k+1},\ctens{\varepsilon}_{k+1},\ctens{\sigma}_{k+1} \rbrace$ at next time step $t_{k+1}$ is sought, given the loading terms $\vect{f}_{k+1} \in \DS,\vect{f}^{N}_{k+1} \in \partial_{N}\DS$ and $\vect{u}^{D}_{k+1} \in \partial_{D}\DS$. The resolution of the problem mainly consists on two steps:

\begin{enumerate}

\item The local integration of the nonlinear constitutive relations that gives $\ctens{\sigma}_{k+1}$ in function of $\vect{u}_{k+1}$ and $\sol_{k}$.

\item The linearization of the global equilibrium equations of the system and their resolution in an iterative way.

\end{enumerate}

The global equilibrium of the structure in space at current time step $t_{k+1}$ can be written as:

$\forall \vect{\utest} \in \SuS(\Omega,0) \com$
\begin{equation}\label{eq:equ_incrm_ap}
\int_{\Omega} \rho \ddot{\vect{u}}_{k+1} \dotp \vect{\utest}  d\Omega +    \int_{\Omega} \ctens{\sigma}_{k+1} : \ctens{\varepsilon}(\vect{\utest})\ d\Omega =  \int_{\Omega} \vect{f}_{k+1} \dotp \vect{\utest} \ d\Omega + \int_{\partial_{N}\Omega} \vect{f}_{k+1}^{N} \dotp \vect{\utest} \ dS
\end{equation}
where the nonlinear stress tensor $\ctens{\sigma}_{k+1}$ writes as a function of the solution $\sol_{k}$ at previous time-step and the displacement increment $\Delta \vect{u}_{k} = \vect{u}_{k+1} - \vect{u}_{k}$ writing:
\begin{equation}\label{eq:CR_incr_ap}
\ctens{\sigma}_{k+1}  = \NLfunc (\ctens{\varepsilon}(\Delta \vect{u}_{k});\sol_{k})
\end{equation}

\subsection{Temporal incremental approximation}

In dynamics, the Newmark method is generally used for the incremental approximation in time \cite{dokainish1989survey,gavin2001numerical}. In the Newmark framework the temporal evolution of the displacement is approximated as:  
\begin{align}\label{eq:Newmark1_ap}
\vect{u}_{k+1} &\approx \vect{u}_{k} + \dt \dot{\vect{u}}_{k} + \dt^{2} \left[ \left( \frac{1}{2} - \Nbeta \right) \ddot{\vect{u}}_{k} + \Nbeta \ddot{\vect{u}}_{k+1} \right] \\
\label{eq:Newmark2_ap}
\dot{\vect{u}}_{k+1} &\approx \dot{\vect{u}}_{k} + \dt \left[ (1-\Ngamma)\ddot{\vect{u}}_{k} + \Ngamma \ddot{\vect{u}}_{k+1} \right]
\end{align}
where the corrections in terms of velocity $\delta \dot{\vect{u}}_{k} = \dot{\vect{u}}_{k+1}- \dot{\vect{u}}_{k}$ and acceleration $\delta \ddot{\vect{u}}_{k} = \ddot{\vect{u}}_{k+1} - \ddot{\vect{u}}_{k}$ are in function of the displacement correction $\delta \vect{u}_{k} = \vect{u}_{k+1} - \vect{u}_{k}$ as: 
\begin{align}
\label{eq:incr_1der_ap}
\delta \dot{\vect{u}}_{k} &= \frac{\Ngamma}{\Nbeta \dt} \delta \vect{u}_{k} - \frac{\Ngamma}{\Nbeta} \dot{\vect{u}}_{k} + \dt \left( 1 - \frac{\Ngamma}{2\Nbeta} \right) \ddot{\vect{u}}_{k} \\
\label{eq:incr_2der_ap}
\delta \ddot{\vect{u}}_{k} &= \frac{1}{\Nbeta \dt^2} \delta \vect{u}_{k} - \frac{1}{\Nbeta \dt} \dot{\vect{u}}_{k} - \frac{1}{2 \Nbeta} \ddot{\vect{u}}_{k}
\end{align}
%
%
%
%
From equations \eqref{eq:Newmark1_ap} and \eqref{eq:Newmark2_ap} one can write the acceleration as:
\begin{equation}\label{eq:acc_pred_ap}
\ddot{\vect{u}}_{k+1} \approx \Acc( \delta \vect{u}_{k} ; \sol_{k} ) =   \frac{ \delta \vect{u}_{k} - \dt \dot{\vect{u}}_{k} - \dt^2 \left( \frac{1}{2} - \Nbeta \right) \ddot{\vect{u}}_{k}}{\dt^2 \Nbeta}
\end{equation}

\subsection{Incremental resolution}

\begin{figure}[H]
\centering
\begin{tikzpicture}[line cap=round,line join=round,>=stealth,x=1.0cm,y=1.0cm,scale=1]
   \draw [domain=-0.2:8][blue][samples=80, smooth][line width=1.2pt] plot(\x,{ln(\x+0.3)-1.5}) ;
   \draw [->][black][line width=1pt][cap=round] (-1,0) -- (8,0);
   \draw (8,0) node[below left] {\color{black}$\Delta \vect{u}$} ;
   \draw [->][black][line width=1pt][cap=round] (0,-4) -- (0,1);
   \draw (7,{ln(7+0.3)-1.5}) node[above] {\color{black}$\rcr(\Delta \vect{u}_{k};\vect{\utest}, s_k)$} ;
   \newcommand{\ys}{0.1}
   \coordinate (Os) at (0,\ys) ;

   \draw (0,0) node[below left] {\color{black}$0$} ;   
   
   \newcommand{\xval}{0}
   \newcommand{\xO}{\xval}
   \coordinate (A0) at (0,{ln(\xval+0.3)-1.5}) ;
   \coordinate (B0) at ({\xval-(ln(\xval+0.3)-1.5)*(\xval+0.3)},0) ;
   \coordinate (B0s) at ({\xval-(ln(\xval+0.3)-1.5)*(\xval+0.3)},\ys) ;
   \draw (A0) node[] {\color{ccqqqq}$\bullet$} ;
   \draw (A0) node[right] {\color{ccqqqq}$\Delta \vect{u}_k^{(0)}=0$} ;
   \draw [-][ccqqqq][line width=1pt][cap=round] (A0) -- (B0);
   \draw [<->][ccqqqq][line width=1pt][above][cap=round] (Os) -- (B0s);
   \draw ({\xval-0.5*(ln(\xval+0.3)-1.5)*(\xval+0.3)},\ys) node[above] {\color{ccqqqq}$ \ \delta \vect{u}_k^{(1)}$} ;
   
   \renewcommand{\xval}{0.81}
   \coordinate (A1) at (\xval,{ln(\xval+0.3)-1.5}) ;
   \coordinate (B1) at ({\xval-(ln(\xval+0.3)-1.5)*(\xval+0.3)},0) ;
   \coordinate (B1s) at ({\xval-(ln(\xval+0.3)-1.5)*(\xval+0.3)},\ys) ;
   \draw (A1) node[] {\color{qqwwtt}$\bullet$} ;
   \draw [-][dashed][black][line width=0.5pt][cap=round] (B0) -- (A1);
   \draw (A1) node[right] {\color{qqwwtt}$\Delta \vect{u}_k^{(1)}$} ;
   \draw [-][qqwwtt][line width=1pt][cap=round] (A1) -- (B1);
   \draw [<->][qqwwtt][line width=1pt][above][cap=round] (B0s) -- (B1s);
   \draw ({\xval-0.5*(ln(\xval+0.3)-1.5)*(\xval+0.3)},\ys) node[above] {\color{qqwwtt}$ \delta \vect{u}_k^{(2)}$} ;
   
   \renewcommand{\xval}{2.36}
   \coordinate (A2) at (\xval,{ln(\xval+0.3)-1.5}) ;
   \coordinate (B2) at ({\xval-(ln(\xval+0.3)-1.5)*(\xval+0.3)},0) ;
   \coordinate (B2s) at ({\xval-(ln(\xval+0.3)-1.5)*(\xval+0.3)},\ys) ;
   \draw (A2) node[] {\color{qqttzz}$\bullet$} ;
   \draw [-][dashed][black][line width=0.5pt][cap=round] (B1) -- (A2);
   \draw (A2) node[below right] {\color{qqttzz}$\Delta \vect{u}_k^{(2)}$} ;
   \draw [-][qqttzz][line width=1pt][cap=round] (A2) -- (B2);
   \draw [<->][qqttzz][line width=1pt][above][cap=round] (B1s) -- (B2s);
   \draw ({\xval-0.5*(ln(\xval+0.3)-1.5)*(\xval+0.3)},\ys) node[above] {\color{qqttzz}$ \delta \vect{u}_k^{(2)}$} ;
   
   \coordinate (A0sup) at (-0.5,{ln(0+0.3)-1.2}) ;
   \draw [->] (A0sup) to[bend right=45] (-0.1,{ln(0+0.3)-1.5});
   \draw (A0sup) node[above] {\color{black}\fbox{$\vect{u}_k$}} ;
   \coordinate (Afsup) at (4.7,-0.5) ;
   \draw [->] (Afsup) to[bend left=45] (4.25,-0.1);
   \draw (Afsup) node[right] {\color{black}\fbox{$\vect{u}_{k+1}$}} ;
   
\end{tikzpicture}
\caption{Calculation of $\Delta \vect{u}_{k}$ as a sum of incremental corrections $\delta \vect{u}_{k}^{(\Ii)}$.}
\label{fig:incr_calc_ap}
\end{figure}
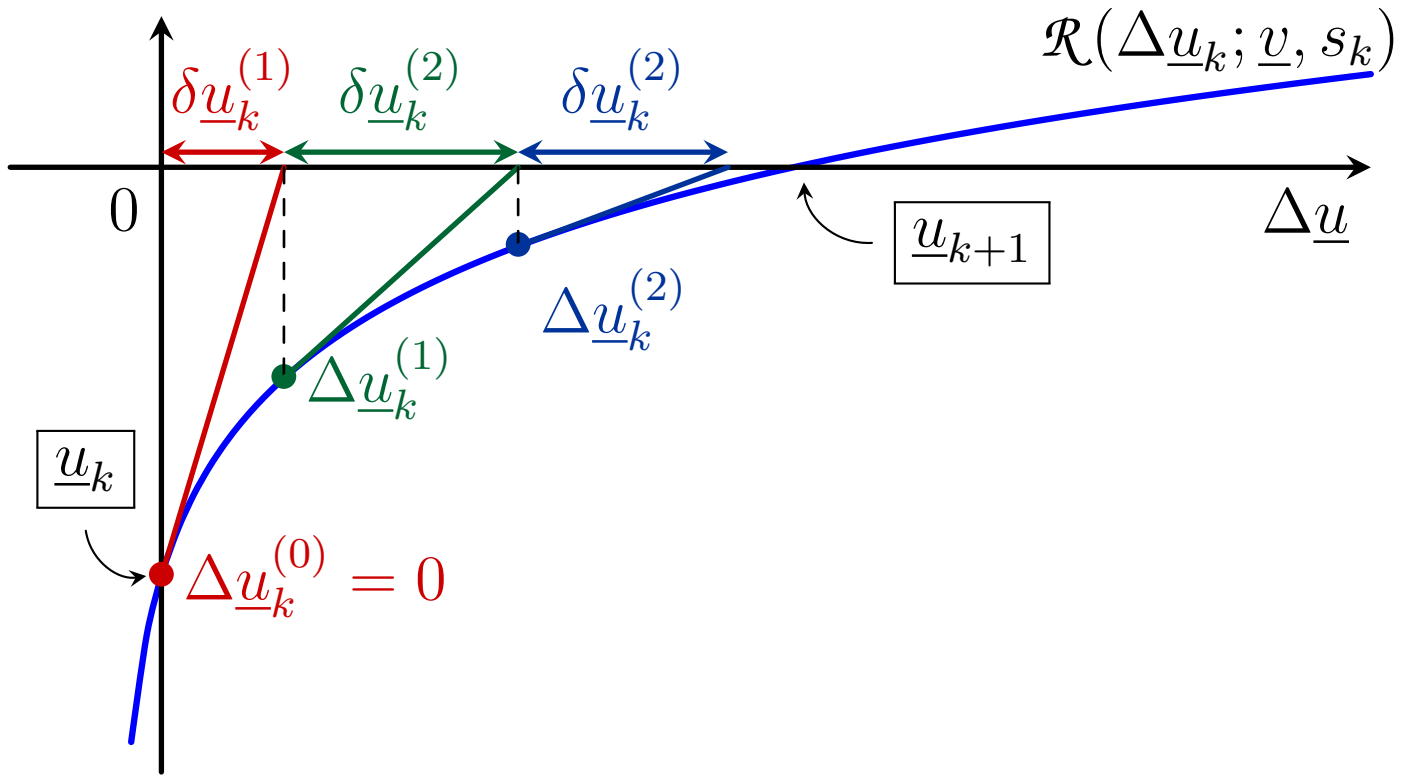

For each time step $t_{k+1}$, the nonlinear problem consists in finding a kinematically admissible correction $\Delta \vect{u}_{k}$ verifying equilibrium \eqref{eq:equ_incrm_ap}, constitutive relations \eqref{eq:CR_incr_ap} and acceleration prediction \eqref{eq:acc_pred_ap}. Hence, the resolution of the global equilibrium consists in finding an incremental $\Delta \vect{u}_{k} \in \SuS( \DS , \Delta \vect{u}_{k}^{D})$ such as:

$\forall \vect{\utest} \in \SuS(\Omega,0) \com$
\begin{equation}\label{eq:residue_incr_ap}
\rcr( \Delta \vect{u}_{k};\vect{\utest},\sol_{k}) = 0
\end{equation}
where the dynamic residual equilibrium writes:

$\forall \vect{\utest} \in \SuS(\Omega,0) \com$
\begin{equation}\label{eq:residue_incr_ap2}
\begin{split}
\rcr( \Delta \vect{u}_{k};\vect{\utest},\sol_{k}) = \int_{\Omega} \rho \Acc( \Delta \vect{u}_{k} ; \sol_{k} ) \dotp \vect{\utest}  d\Omega   + \int_{\Omega} \NLfunc(\ctens{\varepsilon}(\Delta \vect{u}_{k};\sol_{k}) : \ctens{\varepsilon}(\vect{\utest}) d\Omega \\ - \int_{\Omega} \vect{f}_{k+1} \dotp \vect{\utest} \ d\Omega  - \int_{\partial_{N}\Omega} \vect{f}_{k+1}^{N} \dotp \vect{\utest} \ dS
\end{split}
\end{equation}
The residue of Eq.~\eqref{eq:residue_incr_ap2} is minimized by approaching  the incremental displacement $\Delta \vect{u}_{k}$ as the sum of $\Ii+1$ incremental corrections: 
\begin{equation}
\Delta \vect{u}_{k} \approx \Delta \vect{u}_{k}^{(\Ii+1)} = \Delta \vect{u}_{k}^{(\Ii)} + \delta \vect{u}_{k}^{(\Ii)}
\end{equation}
where each incremental correction $\delta \vect{u}_{k}^{(\Ii)}$ is obtained by solving Eq.~\eqref{eq:residue_incr_ap2} linearized around $\Delta \vect{u}_{k}^{(\Ii)}$ in a Newton-Raphson manner, as illustrated in Figure \ref{fig:incr_calc_ap}, which is written:

$\forall \vect{\utest} \in \SuS(\Omega,0) \com$
\begin{equation}
\rcr'(\Delta \vect{u}_{k}^{(\Ii)};\vect{\utest},\sol_{k}) \dotp \delta \vect{u}_{k}^{(\Ii)} = - \rcr(\Delta \vect{u}_{k}^{(\Ii)};\vect{\utest},\sol_{k})
\end{equation}
The functional $\rcr' = \frac{\partial \rcr}{\partial \Delta \vect{u}_{k}^{(\Ii)}}$ corresponds to the tangent linear application of the residue $\rcr$ evaluated at $\Delta \vect{u}_{k}^{(\Ii)}$:
\begin{equation}
\begin{split}
    \rcr'(\Delta \vect{u}_{k}^{(\Ii)};\vect{\utest},\sol_{k}) \dotp \delta \vect{u}_{k}^{(\Ii)} &=  \int_{\Omega} \rho \delta \vect{u}_{k}^{(\Ii)}   \Acc'( \Delta \vect{u}_{k} ; \sol_{k} ) \dotp \vect{\utest} d\Omega + \int_{\Omega} \NLfunc' (\ctens{\varepsilon}(\Delta \vect{u}_{k});\sol_{k}) : \ctens{\eps}(\delta \vect{u}_{k}^{(\Ii)}) :  \ctens{\eps}(\vect{\utest}) d\Omega \\
    &=\int_{\Omega} \rho \delta \vect{u}_{k}^{(\Ii)}  \left(  \frac{1}{\Nbeta \dt^2} \right) \dotp \vect{\utest} d\Omega + \int_{\Omega} \Tanop(\Delta \ctens{\eps}_{k}^{(\Ii)}; \sol_{k} ): \ctens{\eps}(\delta \vect{u}_{k}^{(\Ii)}) : \ctens{\eps}(\vect{\utest}) d\Omega
    \end{split}
\end{equation}
where $\Tanop$ is the tangent operator that can be expressed as:
\begin{equation}
    \Tanop(\Delta \ctens{\eps}_{k}^{(\Ii)}; \sol_{k} ) = \frac{\partial \ctens{\sigma}_{k+1}}{\partial \Delta \ctens{\eps}_{k}}(\Delta \ctens{\eps}^{\Ii}_{k};\sol_{k}) = \Hooke'(\Delta \ctens{\eps}_{k}^{(\Ii)}; \sol_{k} ) +  \left(  \frac{\Ngamma}{\Nbeta \dt}  \right) \Damp'(\Delta \ctens{\eps}_{k}^{(\Ii)};\sol_{k} )
\end{equation}
introducing $\Hooke'$ and $\Damp'$ the tangent stiffness and damping operators.


\subsubsection{Spatial discretization and temporal incremental resolution}\label{anex:NR_resol}

After discretizing the space domain $\SuS$ by using finite elements in space, the solution of Eq.~\eqref{eq:equ_incrm_ap} is searched in the subspace $\SufemS$ of dimension $\nS$. Therefore the vectors of nodal values, the residual at time $t_{k+1}$ writes:

$\forall \discrS{\vect{\utest}} \in \SufemS(\DS,0), \ \forall \SDvect{\utest} \in \RnS \com$
\begin{equation}\label{eq:Discr_NR_equil_ap}
   \underbrace{
   \rcr({\Delta \discrS{\vect{u}}_k;\discrS{\vect{\utest}},\sol_k}) \raisebox{-10pt}{$ $}
   }_{\displaystyle { \SDvect{\utest}^{T} \SDR_{k+1}} \raisebox{10pt}{$ $}}
   \ = \ \underbrace{ 
   \int_{\Omega}\rho \discrS{\ddot{\vect{u}}}_{k+1} \dotp \discrS{\vect{\utest}} \ d\Omega
   }_{\displaystyle \SDvect{\utest}^{T} \SDtens{M} \p {\ddot{\SDvect{u}}_{k+1}} \raisebox{10pt}{$ $}}
    + \underbrace{
   \int_{\Omega} \ctens{\sigma}_{k+1}:\ctens{\eps}(\discrS{\vect{\utest}}) \ d\Omega 
   }_{\displaystyle \SDvect{\utest}^{T} \SDvect{g}_{k+1} \raisebox{10pt}{$ $}}
   \quad \underbrace{
   - \int_{\Omega} \vect{f}_{k+1} \dotp \discrS{\vect{\utest}} \ d\Omega - \int_{\partial\Omega_N} \vect{f}^N_{k+1} \dotp \discrS{\vect{\utest}} \ dS
   }_{\displaystyle - \SDvect{\utest}^{T} \SDvect{f}_{k+1} \raisebox{10pt}{$ $}}
\end{equation}
where we have the inertial loading $\SDtens{M} \p\ddot{\SDvect{u}}_{k+1} \in \RnS$, the vector $\SDvect{g}_{k+1}\in \RnS$ of Internal Forces and the vector $\SDvect{f}_{k+1} \in \RnS$ of external forces.

A discretized version of the tangent operator of the functional $\rcr$ can be introduced writing:
\begin{equation*}
\rcr'(\Delta \vect{u}_{k}^{(\Ii)}; \vect{\utest},\sol_{k}) \dotp \delta \vect{u}_{k}^{(\Ii)} \  \approx \ \SDtens{J}^{(\Ii)}_{k+1} \p \delta \SDvect{u}_{k}^{(\Ii)}
\end{equation*}
where the tangent operator writes in function of the chosen $\Nbeta$ and $\Ngamma$ parameters of the Newmark scheme:
\begin{equation}
\SDtens{J}^{(\Ii)}_{k+1} = \frac{1}{\Nbeta \dt^2} \SDtens{M} + \frac{\Ngamma}{\Nbeta \dt}\SDtens{D}'_{k+1} + \SDtens{K}'^{\p (\Ii)}_{k+1}
\end{equation}
denoting $\SDtens{K}'_k$ and $\SDtens{D}'_k$ the tangent matrices that have to be recomputed at each time step $k$. To simplify the presentation of the proposed hyper-reduction method, here one considers that the damping matrix doesn't depend on time and its fixed, i.e:
\begin{equation}
\SDtens{D} = \SDtens{D}'_{k}
\end{equation}

From the above, at a given time step $k+1$ the following  problem is solved iteratively:
\begin{equation}
\left[  
\frac{1}{\Nbeta \dt^2} \SDtens{M} + \frac{\Ngamma}{\Nbeta \dt}\SDtens{D} + \SDtens{K}'^{\p (\Ii)}_{k+1} \right] \delta \SDvect{u}_{k}^{(\Ii)} = - \SDvect{R}^{(\Ii)}_{k+1}
\end{equation}
which can be reduced to:
\begin{equation}\label{eq:ref_problem}
\SDtens{J}^{(\Ii)}_{k+1} \p \delta \SDvect{u}^{(\Ii)}_{k} =  - \SDvect{R}^{(\Ii)}_{k+1}
\end{equation}

The iterative procedure is applied until a given error threshold is reached, which is given as follows:
\begin{equation}\label{eq:error_NR}
\normi{\SDR^{(\Ii)}_{k+1}}_2 < \epsilon 
\end{equation}
with $\normi{\cdot}_2$ the euclidean norm and $\epsilon$ a small number usually chosen as $\epsilon = 10^{-3}$.

\section{Nonlinear solver and model-order reduction }\label{sec:NNsolver_MOR}

The precedent problem is solved  incrementally in time, where for each time step an iterative process is performed to ensure that the solution correctly verifies the equilibrium equation and in parallel the behavior of the system, which may come from a material or geometrical nonlinearity. This incremental and iterative resolution using the Newton method can be considerably expensive when considering large spatial and temporal domains, where a large number of DoFs are needed to reproduce with a correct level of accuracy the reference solution. In this regard, the following Section \ref{sec:low_rank} introduces the use of model-order reductions to help speeding up the resolution of the problem.

\subsection{Low-rank approximation of the solution}\label{sec:low_rank}

Here the solution $\delta \SDvect{u}_{k}^{(\Ii)}$ is approximated as a low-rank decomposition as follows:
\begin{equation}\label{eq:MOR_approx}
\delta \SDvect{u}_{k}^{(\Ii)} \approx \SDtens{V} \p \SDvect{y}^{(\Ii)}_{k}
\end{equation}
in where we introduce a reduced basis $\SDtens{V} \in \R^{N \times \PGDm}$ of the solution, this basis can be constructed performing a truncated Proper Orthogonal Decomposition (POD) (or equivalently, a truncated Singular Value Decomposition (SVD)), applied to the solution snapshots computed on an exhaustive offline calculation over a parametric domain of interest \cite{karhunen1946spektraltheorie,KOSAMBI,loeve1948fonctions}.

If we inject this approximation into Eq.~\eqref{eq:ref_problem} and we perform a Galerkin projection (project the equations by $\SDtens{V}^T$ at the left), one obtains the following reduced system:
\begin{equation}\label{eq:discr_eq_red}
\SDtens{J}^{r,(\Ii)}_{k+1} \p \delta \SDvect{y}_{k}^{(\Ii)} =  - \SDvect{R}^{r,(\Ii)}_{k+1}    
\end{equation}
where the reduced Jacobian is given by:
\begin{equation}
\SDtens{J}^{r,(\Ii)}_{k+1} = \frac{1}{\Nbeta \dt^2} \SDtens{M}^{r} + \frac{\Ngamma}{\Nbeta \dt} \SDtens{D}^{r} + \SDtens{K}'^{\p r,(\Ii)}_{k+1}
\end{equation}
and the reduced Residual vector as:
\begin{equation}
\SDR^{r,(\Ii)}_{k+1} = \SDtens{M}^{r} \p \ddot{\SDvect{u}}^{(\Ii)}_{k+1} + \SDvect{g}^{r,(\Ii)}_{k+1} - \SDvect{f}^{r}_{k+1}
\end{equation}
with:
\begin{equation*}
\SDtens{M}^{r} =  \SDtens{V}^{T} \SDtens{M} \ \SDtens{V} \ , \  \SDtens{D}^{r} =  
\SDtens{V}^{T} \SDtens{D} \ \SDtens{V} \ , \ \SDtens{K}'^{\p r,(\Ii)}_{k+1} = \SDtens{V}^{T} \SDtens{K}'^{\p (\Ii)}_{k+1} \SDtens{V}
\end{equation*}
and:
\begin{equation*}
\SDvect{R}^{r,(\Ii)}_{k+1} = \SDtens{V}^{T} \SDvect{R}^{(\Ii)}_{k+1}
\end{equation*}

An advantage of Eq.~\eqref{eq:discr_eq_red} consists on its reduced size ($\PGDm \ll N$), which is inexpensive to solved. However, the construction of the reduced operator $\SDtens{J}^{r,(\Ii)}_{k+1}$ as well as the reduced residual vector $\SDvect{R}^{r,(\Ii)}_{k+1}$ needs expensive integration and operations. For the construction of the reduced left-hand side matrix of Eq.~\eqref{eq:discr_eq_red}, the Tangent stiffness matrix operator $\SDtens{K}'^{\p (\Ii)}_{k+1}$ should be entirely constructed at each iteration before projecting it by the reduced basis. The reduced residual vector follows the same expensive operations, here the Internal Force vector $\SDvect{g}^{(\Ii)}_{k+1}$ also needs to be constructed at each iterations. These number of operations drastically reduced the computational efficiency when using reduced-order models when solving nonlinear problems.

To overcome this limitation, hyper-reduction techniques have been developed to reduce the computational cost associated with evaluating nonlinear terms in reduced-order models (ROMs). Among the most widely used approaches are the Discrete Empirical Interpolation Method (DEIM) and the Energy Conserving Sampling and Weighting (ECSW) method. Although both techniques aim to accelerate the evaluation of nonlinear contributions, they rely on fundamentally different approximation strategies.

The DEIM method employs a low-rank approximation of the nonlinear quantities, typically the internal force vector and, when required, its associated tangent operator. This approximation is constructed using a reduced basis and a set of interpolation indices selected through a greedy procedure. One of its main advantages is its relatively non-intrusive implementation, as its construction and evaluation operate primarily at the degrees-of-freedom (DoFs) level, making it relatively straightforward to integrate into existing finite element frameworks. However, approximating the full-order internal force vector and tangent operator can be computationally expensive during the offline stage. Furthermore, since the ultimate objective is to accurately approximate the operators projected onto the reduced space, approximating their full-order counterparts may introduce unnecessary computational effort and potentially compromise the accuracy of the reduced operators.

In contrast, the Energy Conserving Sampling and Weighting (ECSW) method directly targets the approximation of the reduced operators. Rather than approximating the full-order internal force vector and tangent operator, ECSW exploits the element-wise decomposition of the finite element contributions to construct a reduced cubature rule. Specifically, it identifies a representative subset of finite elements and assigns a positive weighting coefficient to each selected element. These weights are determined through an offline training procedure, ensuring that the weighted contributions of the selected elements accurately reproduce the projected internal force vector over a set of representative configurations. By operating directly on the reduced quantities and preserving the underlying element-wise structure, ECSW can retain the Lagrangian structure of the original mechanical system and, consequently, its associated energy-conserving properties. Nevertheless, this approach requires access to the elementary contributions of the finite element formulation, which makes its implementation more intrusive and potentially difficult to integrate into existing finite element codes, particularly when such contributions are not readily accessible.

To address this limitation, this work proposes a variant of ECSW that performs the sampling at the nodal level rather than at the element level. The proposed approach, hereafter referred to as Nodal Energy Conserving Sampling and Weighting (NECSW), aims to retain the main advantages of ECSW, particularly its ability to directly approximate the reduced operators while preserving the underlying mechanical structure, while simplifying its construction and implementation. By relying on nodal sampling, NECSW avoids the need to explicitly access and manipulate elementary operators, resulting in a simpler and less intrusive hyper-reduction strategy.

\section{Nodal Energy Conserving Sampling and Weighting}
\label{sec:NECSW}

The main computational cost of a reduced-order nonlinear solver does not necessarily come from solving the reduced system. Instead, a significant part of the cost can come from assembling the reduced Internal force and Tangent operator. Even though the reduced system has only $m$ unknowns (number of POD modes), with $m \ll N$, their evaluation may still require operations over all $N$ full-order DoFs \cite{amsallem2012nonlinear,farhat2014dimensional,farhat2015structure}.
The purpose of the proposed \emph{Nodal Energy Conserving Sampling and Weighting} (NECSW) method is to reduce this cost further. The main idea is simple: instead of evaluating the reduced operators using all DoFs, NECSW selects a small subset of them and assigns a positive weight to each selected contribution.
Unlike the classical ECSW method, which selects finite elements, NECSW selects DoFs at the nodal level. Therefore, if the full-order problem has $N$ DoFs, only $n$ of them are selected, with:
\begin{equation*}
n \ll N
\end{equation*}
By consequence, the online computational cost can be substantially reduced while retaining the reduced-order formulation and the structure of the original problem.

The selected DoFs and their associated weights are determined in an offline training stage and are then used during the online resolution of the nonlinear problem. The offline procedure consists of two main steps.
\begin{enumerate}
\item \textbf{Generation of representative snapshots.}

This step involves two steps:

$(i)$ The original nonlinear problem is solved classically (without MOR) for a representative set of loading conditions, parameters, boundary conditions, or other quantities of interest. The resulting solutions are used to construct the reduced basis $\SDtens{V}$.

$(ii)$ The nonlinear problem is then solved again (representative loadings, parameters, boundary conditions, etc) using the reduced basis $\SDtens{V}$ computed in step $(i)$. During these calculations, snapshots of the Internal Force and Tangent operator are collected.

\item \textbf{Training of the sampling and weighting operators.}

The snapshots obtained are then used to identify the most important DoFs contributions and their associated weights, in a way one correctly approximate the reduced Internal Force vector and its reduced Tangent Stiffness matrix operators over all the representative snapshots considered.

\end{enumerate}

\subsection{Approximation of the reduced Internal force and Tangent operator}
\label{sec:NECSW_approx}

The inertial, damping and external-force contributions of the reduced problem are linear in the unknowns. The reduced operators $\SDtens{M}^{r}$, $\SDtens{D}^{r}$ and the reduced load vector $\SDvect{f}^{r}_{k+1}$ are therefore computed exactly, once and for all. The only costly quantities are the nonlinear Internal force vector $\SDvect{g}_{k+1}\in\mathbb{R}^{N}$ and the Tangent operator $\SDtens{K}'_{k+1}\in\mathbb{R}^{N\times N}$. NECSW hyper-reduces precisely these two operators.

\paragraph{Exact reduced operators.}
As in Section~\ref{sec:low_rank}, the displacement is approximated in the reduced space as $\SDvect{u}\approx\SDvect{u}_0 +\SDtens{V} \p \SDvect{y}$, where $\SDvect{u}_0$ is the initial displacement (zero when the structure starts from rest) and $\SDvect{y}\in\mathbb{R}^{\PGDm}$ are the reduced coordinates. The exact reduced Internal force and Tangent operator are:
\begin{equation}
\SDvect{g}^{r}=\SDtens{V}^{T}\SDvect{g}\in\mathbb{R}^{\PGDm},
\qquad
\SDtens{K}^{r}=\SDtens{V}^{T}\SDtens{K}'\SDtens{V}=\SDtens{V}^{T}\SDtens{K}^{V}\in\mathbb{R}^{\PGDm\times\PGDm},
\qquad
\SDtens{K}^{V}:=\SDtens{K}'\SDtens{V}\in\mathbb{R}^{N\times\PGDm}.
\end{equation}
The matrix $\SDtens{K}^{V}$, the Tangent operator applied to the reduced basis, is the quantity actually handled by NECSW: only its $\PGDm$ columns are needed, and its $a$-th row is $[\SDtens{K}']_{a,:}\SDtens{V}$, so it can be evaluated row by row without ever assembling $\SDtens{K}'$. 

\textbf{Remark}: For the sake of simplicity, throughout this section, the matrix $\SDtens{K}^{r}$ denotes the reduced tangent stiffness matrix $\SDtens{K}'^{\,r}_{k+1}$ introduced in Section~\ref{sec:low_rank}.

Denoting by $\SDvect{V}_{a}\in\mathbb{R}^{1\times\PGDm}$ the $a$-th row of $\SDtens{V}$, by $g_a$ the $a$-th entry of $\SDvect{g}$ and by $[\SDtens{K}^{V}]_{a,:}\in\mathbb{R}^{1\times\PGDm}$ the $a$-th row of $\SDtens{K}^{V}$, both reduced operators are sums over \emph{all} the DoFs:
\begin{equation}\label{eq:NECSW_exact_sums}
\SDvect{g}^{r}=\sum_{a=1}^{N}\SDvect{V}_{a}^{T}\,g_a,
\qquad
\SDtens{K}^{r}=\sum_{a=1}^{N}\SDvect{V}_{a}^{T}\,[\SDtens{K}^{V}]_{a,:}.
\end{equation}
Evaluating them requires the $N$ rows of $\SDvect{g}$ and $\SDtens{K}^{V}$, which is the bottleneck discussed above. The idea of NECSW is to replace these sums over $N$ terms by weighted sums over a small subset of $n\ll N$ terms.

\paragraph{Sampling operator.}
Let $S=\{s_1,\ldots,s_n\}\subset\{1,\ldots,N\}$ be the set of selected DoFs, with $n\ll N$, and let:
\begin{equation}
\SDtens{P} =
\begin{bmatrix}
\SDvect{e}_{s_1} & \SDvect{e}_{s_2} & \cdots & \SDvect{e}_{s_n}
\end{bmatrix}
\in \mathbb{R}^{N\times n},
\end{equation}
where $\SDvect{e}_{s_e}$ is the $s_e$-th canonical basis vector of $\mathbb{R}^{N}$. For any $\SDvect{z}\in\mathbb{R}^{N}$, $\SDvect{z}_S=\SDtens{P}^{T}\SDvect{z}\in\mathbb{R}^{n}$ keeps only the entries associated with the selected DoFs. Likewise, $\SDtens{P}^{T}\SDtens{K}^{V}\in\mathbb{R}^{n\times\PGDm}$ keeps only the selected rows of $\SDtens{K}^{V}$.

\paragraph{Positive weights.}
Each selected DoF $a\in S$ carries one non-negative weight $w_a\geq0$, shared by all POD modes and by both operators. The weights are gathered in $\SDtens{W}=\operatorname{diag}(w_{s_1},\ldots,w_{s_n})$ and, when convenient, in the vector $\SDvect{w}\in\mathbb{R}^{N}_{\geq0}$ extended by zero outside $S$, so that $\SDtens{P} \p \SDtens{W} \p \SDtens{P}^{T}=\operatorname{diag}(\SDvect{w})$.

\paragraph{Hyper-reduced Internal force.}
Keeping only the selected terms of Eq.~\eqref{eq:NECSW_exact_sums} and weighting them,
\begin{equation}
\label{eq:NECSW_residual}
\boxed{
\widehat{\SDvect{g}}^{r}
=
\SDtens{V}^{T}\SDtens{P}\,\SDtens{W}\,\SDtens{P}^{T}\SDvect{g}
=\sum_{a\in S} w_a\,\SDvect{V}_{a}^{T}\,g_a\ \approx\ \SDvect{g}^{r}.
}
\end{equation}
This expression can be understood in three steps:
\begin{enumerate}
\item $\SDtens{P}^{T}\SDvect{g}$ extracts the Internal force entries of the selected DoFs only. Only $n$ entries of $\SDvect{g}$ are evaluated.
\item $\SDtens{W}$ assigns a positive weight to each selected contribution. These weights compensate, as accurately as possible, for the $N-n$ contributions that are not evaluated.
\item $\SDtens{V}^{T}\SDtens{P}$ projects the weighted sampled contributions onto the reduced space.
\end{enumerate}

\paragraph{Hyper-reduced Tangent operator.}
Using the \emph{same sampled DoFs and the same weights},
\begin{equation}
\label{eq:NECSW_Jacobian}
\boxed{
\widehat{\SDtens{K}}^{r}
=
\SDtens{V}^{T}\SDtens{P}\,\SDtens{W}\,\SDtens{P}^{T}\SDtens{K}^{V}
=\sum_{a\in S} w_a\,\SDvect{V}_{a}^{T}\,[\SDtens{K}^{V}]_{a,:}\ \approx\ \SDtens{K}^{r}.
}
\end{equation}
Only the $n$ rows of $\SDtens{K}'$ indexed by $S$ are needed, each multiplied by $\SDtens{V}$.

\paragraph{Offline snapshots and notation.}
The set $S$ and the weights are trained offline on snapshots collected while solving the problem with the POD-ROM (step $(ii)$ of the offline stage above). We denote by $N_s^{R}$ the number of Internal force snapshots and by $N_s^{J}$ the number of Tangent operator snapshots. For the $s$-th snapshot, the stored quantities are:
\begin{equation}
\SDvect{g}^{(s)}\in\mathbb{R}^{N}\ \ (s=1,\ldots,N_s^{R}),
\qquad
\SDtens{K}^{V,(s)}=\SDtens{K}'^{(s)}\SDtens{V}\in\mathbb{R}^{N\times\PGDm}\ \ (s=1,\ldots,N_s^{J}),
\end{equation}
together with their exact reduced counterparts $\SDvect{g}^{r,(s)}=\SDtens{V}^{T}\SDvect{g}^{(s)}$ and $\SDtens{K}^{r,(s)}=\SDtens{V}^{T}\SDtens{K}^{V,(s)}$. The two numbers $N_s^{R}$ and $N_s^{J}$ need not be equal, and in general $N_s^{J} = N_s^{R} \times \PGDm$ when considering the same number of snapshots related to the Tangent and Internal force (this is because we treat the Tangent operator times the reduced basis $\SDtens{K}^{V}$). Hats denote hyper-reduced quantities, $\widehat{\SDvect{g}}^{r,(s)}$ and $\widehat{\SDtens{K}}^{r,(s)}$, obtained with Eqs.~\eqref{eq:NECSW_residual} and \eqref{eq:NECSW_Jacobian} on the $s$-th snapshot.

\paragraph{Remarks.}

\begin{itemize}

\item \textbf{Common set and weights.} The Internal force and the Tangent operator share the same sampling matrix and weights, $\SDtens{P}$ and $\SDtens{W}$. Online, a single loop over $S$ therefore evaluates both $\SDvect{g}$ and $\SDtens{K}^{V}$.

\item \textbf{Lagrangian structure.} The exact reduced tangent $\SDtens{K}^{r}$ is symmetric, but the DoF-level approximation of Eq.~\eqref{eq:NECSW_Jacobian} is not symmetric by construction. The symmetry (Lagrangian structure) is therefore promoted by a penalization term in the offline training, as explained in Section~\ref{sec:NECSW_Lagrangian}.
\end{itemize}

\subsection{Lagrangian structure and its weak preservation}
\label{sec:NECSW_Lagrangian}

\paragraph{Lagrangian structure of the reduced model.}
For a conservative system, the Internal force derives from a potential $\Pi$:
\begin{equation}
\SDvect{g}(\SDvect{u})=\nabla\Pi(\SDvect{u}),
\qquad
\SDtens{K}'(\SDvect{u})=\nabla^{2}\Pi(\SDvect{u}),
\end{equation}
so that the tangent stiffness is symmetric. The Galerkin projection onto $\SDtens{V}$ preserves this structure: with $\SDvect{u}=\SDvect{u}_0 + \SDtens{V} \p \SDvect{y}$ and $\Pi^{r}(\SDvect{y})=\Pi(\SDvect{u}_0 +\SDtens{V} \p \SDvect{y})$,
\begin{equation}
\SDvect{g}^{r}(\SDvect{y})=\SDtens{V}^{T}\SDvect{g}(\SDvect{u}_0 + \SDtens{V} \p \SDvect{y}) = \nabla_{\SDvect{y}}\Pi^{r}(\SDvect{y}),
\qquad
\SDtens{K}^{r}(\SDvect{y})=\SDtens{V}^{T}\SDtens{K}'\SDtens{V}=\nabla^{2}_{\SDvect{y}}\Pi^{r}(\SDvect{y}),
\end{equation}
and $\SDtens{K}^{r}$ remains symmetric. The reduced model is therefore itself a Lagrangian (variational) system.

\paragraph{Element-level versus DoF-level sampling.}
In classical ECSW, the sampled quantities are element contributions $\SDvect{g}_e=\nabla\Pi_e$, each being the gradient of an element potential energy $\Pi_e$. A positively weighted sum of such contributions is the gradient of the hyper-reduced potential $\widetilde{\Pi}=\sum_{e}\xi_e\Pi_e$, and its Tangent operator is symmetric \emph{by construction}. A DoF-level contribution $g_a=\partial\Pi/\partial u_a$ is different: it involves all the elements adjacent to the DoF $a$ and is not the gradient of any ``DoF potential''. The structure is therefore not preserved automatically by NECSW.

\paragraph{Consistency of the shared sampling.}
The hyper-reduced Internal force is
$\widehat{\SDvect{g}}^{r}(\SDvect{y}) = \SDtens{V}^{T}\SDtens{P} \p \SDtens{W} \p \SDtens{P}^{T}\SDvect{g}(\SDvect{u}_0 + \SDtens{V} \p \SDvect{y})$. If $\SDtens{K}'$ is the exact derivative of $\SDvect{g}$ (consistent tangent), its Jacobian with respect to $\SDvect{y}$ is:
\begin{equation}
\frac{\partial\widehat{\SDvect{g}}^{r}}{\partial\SDvect{y}}
=\SDtens{V}^{T}\SDtens{P} \p \SDtens{W} \p \SDtens{P}^{T}\SDtens{K}'\SDtens{V}
=\widehat{\SDtens{K}}^{r},
\end{equation}
which is exactly the hyper-reduced tangent of Eq.~\eqref{eq:NECSW_Jacobian}. This is a direct consequence of using the same $\SDtens{P}$ and $\SDtens{W}$ for $\SDvect{g}$ and $\SDtens{K}^{V}$, so the hyper-reduced Newton solver is a true Newton method for the hyper-reduced force. Furthermore, a smooth vector field derives from a potential if and only if its Jacobian is symmetric. The hyper-reduced model is thus Lagrangian if and only if $\widehat{\SDtens{K}}^{r}(\SDvect{y})$ is symmetric for all states $\SDvect{y}$.

\paragraph{Symmetry as a linear condition on the weights.}
For a given snapshot $s$, the asymmetry of the reconstructed tangent is linear in the weights:
\begin{equation}
\label{eq:NECSW_asym_linear}
\widehat{K}^{r,(s)}_{ij}-\widehat{K}^{r,(s)}_{ji}
=\sum_{a\in S}w_a\left(V_{a,i}\,K^{V,(s)}_{a,j}-V_{a,j}\,K^{V,(s)}_{a,i}\right),
\qquad i<j .
\end{equation}
Requiring Eq.~\eqref{eq:NECSW_asym_linear} to vanish for all Tangent snapshots gives a homogeneous linear system with $N_s^{J}\PGDm(\PGDm-1)/2$ rows and only $n$ unknowns. Imposing it as a hard constraint together with $\SDvect{w}\geq0$ and the approximation requirements would typically leave a very small feasible set, because the number of constraints is generally much larger than $n$. NECSW therefore imposes the symmetry \emph{weakly}.

\paragraph{Weak preservation through a penalization.}
Each snapshot is given a scalar normalization factor, equal to the Frobenius norm of its exact reduced tangent,
\begin{equation}
\label{eq:NECSW_sym_norm_factor}
\phi^{(s)}=\left\|\SDtens{K}^{r,(s)}\right\|_F+\varepsilon,
\qquad s=1,\ldots,N_s^{J},
\end{equation}
with $\varepsilon\ll1$ (here $10^{-14}$) used only to avoid divisions by zero. A scalar factor is used because it preserves the symmetry of the matrix, whereas a per-column scaling would not. Since $\sum_{i<j}(\widehat{K}^{r}_{ij}-\widehat{K}^{r}_{ji})^{2}=\tfrac12\|\widehat{\SDtens{K}}^{r}-\widehat{\SDtens{K}}^{rT}\|_F^{2}$, the penalty is
\begin{equation}
\label{eq:NECSW_NNLS_S}
\mathcal{C}_S(\SDvect{w})=\sum_{s=1}^{N_s^{J}}\sum_{i<j}
\left(\frac{\widehat{K}^{r,(s)}_{ij}-\widehat{K}^{r,(s)}_{ji}}{\phi^{(s)}}\right)^{2}
=\frac12\sum_{s=1}^{N_s^{J}}
\frac{\left\|\widehat{\SDtens{K}}^{r,(s)}-\widehat{\SDtens{K}}^{r,(s)T}\right\|_F^{2}}{\left(\phi^{(s)}\right)^{2}},
\end{equation}
i.e.\ the squared relative asymmetry of the reconstructed tangents. It is added, with weight $\alpha_S=\lambda_S\PGDm$, to the least-squares problem that defines the weights and to the score that drives the greedy selection (Section~\ref{sec:NECSW_train}). The weights and the selected DoFs are thus chosen to be accurate \emph{and} to make $\widehat{\SDtens{K}}^{r}$ as symmetric as possible. The achieved asymmetry is monitored by the relative measure
\begin{equation}
\epsilon_A=100\sqrt{\frac{1}{N_s^{J}}\sum_{s=1}^{N_s^{J}}
\frac{\left\|\widehat{\SDtens{K}}^{r,(s)}-\widehat{\SDtens{K}}^{r,(s)T}\right\|_F^{2}}{\left(\phi^{(s)}\right)^{2}}}\ [\%].
\end{equation}

Even without the penalty, the fit alone limits the asymmetry. Since the exact $\SDtens{K}^{r,(s)}$ is symmetric,
$\widehat{\SDtens{K}}^{r}-\widehat{\SDtens{K}}^{rT}=(\widehat{\SDtens{K}}^{r}-\SDtens{K}^{r})-(\widehat{\SDtens{K}}^{r}-\SDtens{K}^{r})^{T}$, and hence
\begin{equation}\label{eq:bound_sym}
\left\|\widehat{\SDtens{K}}^{r}-\widehat{\SDtens{K}}^{rT}\right\|_F\leq2\left\|\widehat{\SDtens{K}}^{r}-\SDtens{K}^{r}\right\|_F .
\end{equation}
The penalty acts on top of this bound and drives the asymmetry well below the approximation error when the data allow it.

\paragraph{Why the preservation is only weak.}
The Lagrangian structure is preserved in an approximate sense only, for the following reasons.
\begin{itemize}
\item The symmetry is penalized, not enforced: $\mathcal{C}_S>0$ in general, so $\epsilon_A$ is small but non-zero.
\item It is enforced only on the training snapshots. For an unseen state $\SDvect{y}$ visited online, the asymmetry of $\widehat{\SDtens{K}}^{r}(\SDvect{y})$ is not controlled, however is bounded by Eq.~\eqref{eq:bound_sym}.

\item The penalty competes with the approximation accuracy, the positivity of the weights and the sparsity of the sampling. The parameter $\lambda_S$ sets the trade-off: $\lambda_S=0$ recovers a pure data fit without any structural information, whereas large values favor symmetry at the expense of accuracy or of a larger number of selected DoFs.
\item The numerical tangent of the training data is itself symmetric only up to numerical precision. The asymmetry of the exact reduced Tangent operators, reported before training, gives the reference floor for $\epsilon_A$.
\end{itemize}
Consequently, properties that rely on the exact variational structure, such as the discrete energy balance of the time integrator, are inherited only approximately by the hyper-reduced model. The Newton iteration itself is not affected, since the reduced Newton matrix is simply solved as a general (not necessarily symmetric) $\PGDm\times\PGDm$ matrix.

\subsection{Sampling DoFs and weights determination}
\label{sec:NECSW_train}

The sampled set $S$ and the weights are determined offline from the snapshots of the Internal force and of the Tangent operator introduced in Section~\ref{sec:NECSW_approx}. They are obtained by a \emph{greedy selection} of DoFs, one DoF at a time, combined with a \emph{joint non-negative least-squares (NNLS)} fit of the weights. The procedure is organized in four steps: the snapshots are decomposed into per-DoF contributions (Section~\ref{sec:Res_NECSW}) and normalized, the weights are written as the solution of a single NNLS problem (Section~\ref{sec:Jac_NECSW}), and the DoFs are added greedily by correlation with the current misfit (Section~\ref{sec:greedy_NECSW}).

The snapshots are split into a \emph{training} set, used both for the selection and for the weights, and a \emph{test} set, used only to assess the generalization of the reconstruction (in this work, a random $80\%/20\%$ split). In what follows, $N_s^{R}$ and $N_s^{J}$ denote the numbers of \emph{training} snapshots.

\subsubsection{Per-DoF contributions}
\label{sec:Res_NECSW}

By Eq.~\eqref{eq:NECSW_exact_sums}, the contribution of DoF $a$ to the $i$-th reduced coordinate of the Internal force of snapshot $s$ is $V_{a,i}\,g^{(s)}_a$, and its contribution to the entry $(i,j)$ of the reduced tangent is $V_{a,i}\,K^{V,(s)}_{a,j}$. For a weight vector $\SDvect{w}\in\mathbb{R}^{N}_{\geq0}$ (with $w_a=0$ for $a\notin S$), the reconstructions are
\begin{equation}
\widehat{g}^{\,r,(s)}_i=\sum_{a=1}^{N} w_{a}\,V_{a,i}\,g^{(s)}_a,
\qquad
\widehat{K}^{r,(s)}_{ij}=\sum_{a=1}^{N} w_{a}\,V_{a,i}\,K^{V,(s)}_{a,j},
\end{equation}
which are linear in $\SDvect{w}$. Setting $w_a=1$ for all $a$ recovers the exact reduced operators.

\subsubsection{Normalizations}

The snapshot data can differ by orders of magnitude (transient peaks versus near-equilibrium states). To make every snapshot count equally in a \emph{relative} sense, each term of the training problem is normalized by the norm of its own target:

For the Internal force per snapshot we have:
\begin{equation}
\label{eq:NECSW_norm_factor}
\eta^{(s)} = \left\|\SDvect{g}^{r,(s)}\right\|_2+\varepsilon,
\quad s=1,\ldots,N_s^{R}
\end{equation}

For the Tangent operator, per reduced column:
\begin{equation}
\label{eq:NECSW_Jac_norm_factor}
\zeta^{(s,j)} = \left\|\SDtens{K}^{r,(s)}\SDvect{e}_j\right\|_2+\varepsilon,
\quad s=1,\ldots,N_s^{J},\quad j=1,\ldots,\PGDm
\end{equation}

%
%
while the symmetry term uses the scalar per-snapshot factor $\phi^{(s)}$ of Eq.~\eqref{eq:NECSW_sym_norm_factor}.

\subsubsection{Joint non-negative least-squares problem}
\label{sec:Jac_NECSW}

The weights are determined by minimizing the sum of three relative squared errors. The first is the Tangent operator term,
\begin{equation}\label{eq:NECSW_NNLS_J}
\mathcal{C}_J(\SDvect{w})=\sum_{s=1}^{N_s^{J}}\sum_{j=1}^{\PGDm}\sum_{i=1}^{\PGDm}
\left(\frac{K^{r,(s)}_{ij}-\widehat{K}^{r,(s)}_{ij}}{\zeta^{(s,j)}}\right)^{2}.
\end{equation}
The second is the Internal force term,
\begin{equation}\label{eq:NECSW_NNLS_R}
\mathcal{C}_R(\SDvect{w})=\sum_{s=1}^{N_s^{R}}\sum_{i=1}^{\PGDm}
\left(\frac{g^{r,(s)}_{i}-\widehat{g}^{\,r,(s)}_{i}}{\eta^{(s)}}\right)^{2}.
\end{equation}
The third is the symmetry penalty $\mathcal{C}_S$ of Eq.~\eqref{eq:NECSW_NNLS_S}, whose exact value is $0$. The weights solve
\begin{equation}\label{eq:NECSW_NNLS}
\boxed{
\SDvect{w}=\underset{\SDvect{w}^{\ast}\geq 0}{\operatorname{arg\,min}}\;
\mathcal{C}_J(\SDvect{w}^{\ast})+\alpha_R\,\mathcal{C}_R(\SDvect{w}^{\ast})+\alpha_S\,\mathcal{C}_S(\SDvect{w}^{\ast})
}
\end{equation}
with $\alpha_R=\lambda_R\,\frac{\PGDm N_s^{J}}{N_s^{R}}$ and $\alpha_S=\lambda_S\,\PGDm$.

Here $\lambda_R$ and $\lambda_S$ are user-defined parameters (both set to $1$ in this work, with $\lambda_R=0$ giving a Tangent-only fit). The factor $\PGDm N_s^{J}/N_s^{R}$ balances the number of normalized Tangent columns against the number of normalized Internal force snapshots, and the factor $\PGDm$ in $\alpha_S$ accounts for the unit norm of every normalized Tangent column. The non-negativity constraint is essential because the weights are interpreted as quadrature weights.

\paragraph{Matrix form.}
Each term of Eq.~\eqref{eq:NECSW_NNLS} is the squared norm of an expression that is linear in $\SDvect{w}$. Stacking the three terms yields a standard NNLS problem $\min_{\SDvect{w}\geq0}\|\SDtens{G}\SDvect{w}-\SDvect{b}\|_2^{2}$ whose unknowns are indexed by the DoFs, i.e.\ \emph{column $a$ of $\SDtens{G}$ gathers the normalized contributions of DoF $a$ to every target}. The matrix is made of three blocks,
\begin{equation}\label{eq:NECSW_G_blocks}
\SDtens{G}=\begin{bmatrix}\SDtens{G}_J\\ \SDtens{G}_S\\ \SDtens{G}_R\end{bmatrix},
\qquad
\SDvect{b}=\begin{bmatrix}\SDvect{b}_J\\ \SDvect{0}\\ \SDvect{b}_R\end{bmatrix},
\end{equation}
with entries, for $a=1,\ldots,N$,

\begin{equation}
\label{eq:NECSW_GJ}
\begin{aligned}
[\SDtens{G}_J]_{(s,i,j),a}
&= \frac{V_{a,i}\,K^{V,(s)}_{a,j}}{\zeta^{(s,j)}}, \quad 
[\SDvect{b}_J]_{(s,i,j)}
= \frac{K^{r,(s)}_{ij}}{\zeta^{(s,j)}},
\\[-1pt]
&\quad s=1,\ldots,N_s^{J},
\quad i,j=1,\ldots,\PGDm.
\end{aligned}
\end{equation}

\begin{equation}
\label{eq:NECSW_GS}
\begin{aligned}
[\SDtens{G}_S]_{(s,i,j),a}
&= \sqrt{\alpha_S}\,
\frac{V_{a,i}\,K^{V,(s)}_{a,j}
      -V_{a,j}\,K^{V,(s)}_{a,i}}
     {\phi^{(s)}}, \quad
[\SDvect{0}]_{(s,i,j)}
= 0,
\\[-1pt]
&\quad s=1,\ldots,N_s^{J},
\quad i<j.
\end{aligned}
\end{equation}
and
\begin{equation}
\label{eq:NECSW_GR}
\begin{aligned}
[\SDtens{G}_R]_{(s,i),a}
&= \sqrt{\alpha_R}\,
\frac{V_{a,i}\,g^{(s)}_a}{\eta^{(s)}}, \quad
[\SDvect{b}_R]_{(s,i)}
= \sqrt{\alpha_R}\,
\frac{g^{r,(s)}_i}{\eta^{(s)}},
\\[-1pt]
&\quad s=1,\ldots,N_s^{R},
\quad i=1,\ldots,\PGDm.
\end{aligned}
\end{equation}

%
Therefore $\|\SDtens{G} \p \SDvect{w}-\SDvect{b}\|_2^2=\mathcal{C}_J+\alpha_R\mathcal{C}_R+\alpha_S\mathcal{C}_S$, and $\SDtens{G}\in\mathbb{R}^{N_{\mathrm{rows}}\times N}$ with $N_{\mathrm{rows}}=\left(\PGDm^2+\PGDm(\PGDm-1)/2\right)N_s^{J}+\PGDm N_s^{R}$ rows. For a candidate set $S$, the weights are obtained by solving the NNLS problem restricted to the columns of $S$,
\begin{equation}\label{eq:NECSW_NNLS_restricted}
\SDvect{w}_S=\underset{\SDvect{w}_S\geq0}{\operatorname{arg\,min}}\ \left\|\SDtens{G}_{:,S}\,\SDvect{w}_S-\SDvect{b}\right\|_2^{2},
\end{equation}
where $\SDtens{G}_{:,S}$ collects the columns of $\SDtens{G}$ indexed by $S$.

\subsubsection{Greedy selection of the DoFs}
\label{sec:greedy_NECSW}

The set $S$ is built incrementally, starting from $S=\emptyset$ and $\SDvect{w}=\SDvect{0}$. The selection is driven by the Tangent operator and symmetry rows only, i.e.\ by the sub-system
\begin{equation}
\SDtens{G}^{\mathrm{sel}}=\begin{bmatrix}\SDtens{G}_J\\ \SDtens{G}_S\end{bmatrix},
\qquad
\SDvect{b}^{\mathrm{sel}}=\begin{bmatrix}\SDvect{b}_J\\ \SDvect{0}\end{bmatrix},
\end{equation}
whose columns are built from the snapshots $\SDtens{K}^{V,(s)}$ of the Tangent operator. The Internal force rows $\SDtens{G}_R$ do not enter the selection, only the weight fit. This is due to the fact that the Tangent operator by itself contains information related to the Internal force, and additionally numerically speaking, correctly approximating the Tangent operator allows to ensure the stability in the online resolution phase.

At a given iteration, the current misfit of the selection sub-system is
\begin{equation}\label{eq:NECSW_misfit}
\SDvect{r}=\SDvect{b}^{\mathrm{sel}}-\SDtens{G}^{\mathrm{sel}}\SDvect{w}.
\end{equation}
For $S=\emptyset$ one has $\SDvect{w}=\SDvect{0}$ and thus $\SDvect{r}=\SDvect{b}^{\mathrm{sel}}$. The \emph{score} of every candidate DoF $a\notin S$ is the correlation of its column with the misfit,
\begin{equation}\label{eq:NECSW_score}
\rho_a=\left(\SDtens{G}^{\mathrm{sel}}_{:,a}\right)^{T}\SDvect{r},
\qquad\text{i.e.}\qquad
\SDvect{\rho}=\left(\SDtens{G}^{\mathrm{sel}}\right)^{T}\SDvect{r},
\end{equation}
and the DoF $a^{\star}=\operatorname{arg\,max}_{a\notin S}\rho_a$ is added to $S$. This choice has a direct interpretation. The gradient of the selection cost $\tfrac12\|\SDtens{G}^{\mathrm{sel}}\SDvect{w}-\SDvect{b}^{\mathrm{sel}}\|_2^2$ with respect to the weight $w_a$ is $-\rho_a$. A DoF with a large positive score is therefore the one for which switching on a positive weight (starting from $w_a=0$) decreases the misfit the fastest, and a DoF with $\rho_a\leq0$ cannot decrease it without a negative weight, which is forbidden. This is the same criterion as in the active-set algorithm for NNLS. Written out, the score contains both the Tangent and the symmetry terms,
\begin{equation}
\rho_a=\sum_{s=1}^{N_s^{J}}\sum_{i,j=1}^{\PGDm}
\frac{V_{a,i}K^{V,(s)}_{a,j}}{\zeta^{(s,j)}}\,r^{J,(s)}_{ij}
+\alpha_S\sum_{s=1}^{N_s^{J}}\sum_{i<j}
\frac{V_{a,i}K^{V,(s)}_{a,j}-V_{a,j}K^{V,(s)}_{a,i}}{\phi^{(s)}}\,r^{S,(s)}_{ij},
\end{equation}
where $r^{J,(s)}_{ij}=\left(K^{r,(s)}_{ij}-\widehat{K}^{r,(s)}_{ij}\right)/\zeta^{(s,j)}$ and $r^{S,(s)}_{ij}=-\left(\widehat{K}^{r,(s)}_{ij}-\widehat{K}^{r,(s)}_{ji}\right)/\phi^{(s)}$ are the entries of $\SDvect{r}$ associated with the Tangent and symmetry rows, respectively.

Once $a^{\star}$ is added to $S$, \emph{all} the weights are recomputed by solving Eq.~\eqref{eq:NECSW_NNLS_restricted}, and the misfit $\SDvect{r}$ is updated with Eq.~\eqref{eq:NECSW_misfit}. Because the weights are re-fitted jointly, the misfit is no longer orthogonal to the columns already selected, so the DoFs of $S$ are explicitly excluded from the candidates. Selected DoFs are never removed from $S$, even if their weight vanishes.

\paragraph{Stopping criterion and error measures.}
The loop stops when the global relative Tangent operator error on the training set,
\begin{equation}
\epsilon_J=100\sqrt{\frac{1}{\PGDm N_s^{J}}\sum_{s=1}^{N_s^{J}}\sum_{j=1}^{\PGDm}
\frac{\left\|\left(\SDtens{K}^{r,(s)}-\widehat{\SDtens{K}}^{r,(s)}\right)\SDvect{e}_j\right\|_2^{2}}{\left(\zeta^{(s,j)}\right)^{2}}}\ [\%],
\end{equation}
falls below a prescribed tolerance (here $2\,\%$), or if no unselected DoF has a positive score ($\rho_{a^{\star}}\leq0$). Alternatively, one may also require the Internal force error
\begin{equation}
\epsilon_R=100\sqrt{\frac{1}{N_s^{R}}\sum_{s=1}^{N_s^{R}}\frac{\left\|\SDvect{g}^{r,(s)}-\widehat{\SDvect{g}}^{\,r,(s)}\right\|_2^2}{\left(\eta^{(s)}\right)^2}}\ [\%]
\end{equation}
to be below the same tolerance. The asymmetry $\epsilon_A$ (Section~\ref{sec:NECSW_Lagrangian}) is monitored during the iterations. The three measures $\epsilon_J$, $\epsilon_R$ and $\epsilon_A$ are also evaluated on the test snapshots, which are not used in the selection nor in the fit, to assess generalization. Algorithm~\ref{alg:NECSW_offline} summarizes the offline stage.

The output of the offline stage is a \emph{single} sparse set and a single weight vector,
\begin{equation*}
S\subset\{1,\ldots,N\},\qquad \SDvect{w}_S=\begin{bmatrix}w_{s_1}&\cdots&w_{s_n}\end{bmatrix}^{T}\in\mathbb{R}^{n}_{\geq0},
\end{equation*}
defining $\SDtens{P}$ and $\SDtens{W}=\operatorname{diag}(\SDvect{w}_S)$ for both the Internal force and the Tangent operator.

\begin{algorithm}[H]
\caption{Offline training of the NECSW sampling set and weights.}
\label{alg:NECSW_offline}
\KwIn{Reduced basis $\SDtens{V}$; training snapshots $\{\SDvect{g}^{(s)}\}_{s=1}^{N_s^R}$ and $\{\SDtens{K}^{V,(s)}\}_{s=1}^{N_s^J}$; tolerance $\epsilon_{tol}$; parameters $\lambda_R$, $\lambda_S$}
\KwOut{Sampled set $S$; weights $\SDvect{w}_S\in\mathbb{R}^{n}_{\geq0}$}
Compute $\SDvect{g}^{r,(s)}$, $\SDtens{K}^{r,(s)}$, the factors $\eta^{(s)}$, $\zeta^{(s,j)}$, $\phi^{(s)}$ (Eqs.~\eqref{eq:NECSW_norm_factor}, \eqref{eq:NECSW_Jac_norm_factor}, \eqref{eq:NECSW_sym_norm_factor}) and $\alpha_R$, $\alpha_S$\;
Assemble $\SDtens{G}$, $\SDvect{b}$ (Eqs.~\eqref{eq:NECSW_GJ}--\eqref{eq:NECSW_GR}); extract $\SDtens{G}^{\mathrm{sel}}$, $\SDvect{b}^{\mathrm{sel}}$\;
$S\leftarrow\emptyset$; $\SDvect{w}\leftarrow\SDvect{0}$; $\SDvect{r}\leftarrow\SDvect{b}^{\mathrm{sel}}$; $\epsilon_J\leftarrow100$\;
\While{$\epsilon_J>\epsilon_{tol}$ \textbf{and} $|S|<N$}{
    $\SDvect{\rho}\leftarrow\left(\SDtens{G}^{\mathrm{sel}}\right)^{T}\SDvect{r}$ \tcp*{Eq.~\eqref{eq:NECSW_score}}
    $\rho_a\leftarrow-\infty$ for all $a\in S$\;
    $a^{\star}\leftarrow\operatorname{arg\,max}_{a}\rho_a$\;
    \lIf{$\rho_{a^{\star}}\leq0$}{\textbf{break}}
    $S\leftarrow S\cup\{a^{\star}\}$\;
    Solve the NNLS problem~\eqref{eq:NECSW_NNLS_restricted} for $\SDvect{w}_S\geq0$, and set $w_a=0$ for $a\notin S$\;
    $\SDvect{r}\leftarrow\SDvect{b}^{\mathrm{sel}}-\SDtens{G}^{\mathrm{sel}}\SDvect{w}$\;
    Update $\epsilon_J$ (and $\epsilon_R$, $\epsilon_A$)\;
}
\Return $S$, $\SDvect{w}_S$\;
\end{algorithm}

\subsection{Summary of the NECSW procedure}
\label{sec:NECSW_summary}

The complete NECSW procedure can be summarized as follows.

\paragraph{Offline stage.}
\begin{enumerate}

\item Solve representative full-order nonlinear problems and construct the reduced basis $\SDtens{V}$ from the resulting snapshots (POD).

\item Solve the representative problems again with the POD-ROM and collect the snapshots of the Internal force $\SDvect{g}^{(s)}$ and of the Tangent operator applied to the basis, $\SDtens{K}^{V,(s)}=\SDtens{K}'^{(s)}\SDtens{V}$. Split them into training and test sets.

\item Decompose the reduced Internal force and Tangent operator into per-DoF contributions $V_{a,i}\,g_a$ and $V_{a,i}\,K^{V}_{a,j}$, normalize them (Eqs.~\eqref{eq:NECSW_norm_factor}, \eqref{eq:NECSW_Jac_norm_factor}, \eqref{eq:NECSW_sym_norm_factor}) and assemble the NNLS system $\SDtens{G} \p \SDvect{w}\approx\SDvect{b}$ (Eq.~\eqref{eq:NECSW_G_blocks}).

\item Select the DoFs greedily with the correlation score $\SDvect{\rho}=(\SDtens{G}^{\mathrm{sel}})^{T}\SDvect{r}$ and, at each iteration, refit one positive weight per selected DoF with a single NNLS problem that jointly fits the Tangent operator and the Internal force and includes the symmetry penalization (Algorithm~\ref{alg:NECSW_offline}). This yields one sparse set $S$ and one weight vector $\SDvect{w}_S$, shared by the Internal force and the Tangent operator.

\end{enumerate}

\paragraph{Online stage.}
\begin{enumerate}
\setcounter{enumi}{4}

\item At each Newton iteration, evaluate only the rows of $\SDvect{g}$ and of $\SDtens{K}^{V}=\SDtens{K}'\SDtens{V}$ associated with $S$, and approximate the reduced operators with Eqs.~\eqref{eq:NECSW_residual} and \eqref{eq:NECSW_Jacobian} (Algorithm~\ref{alg:NECSW_online}).

\item Assemble and solve the small $\PGDm\times\PGDm$ reduced Newton system (Algorithm~\ref{alg:NECSW_Newton}).

\end{enumerate}

\begin{algorithm}[H]
\caption{Online NECSW evaluation of the hyper-reduced Internal force and Tangent operator, and assembly of the reduced Newton residual and Jacobian, at Newton iteration $(\Ii)$ of time step $k+1$.}
\label{alg:NECSW_online}
\KwIn{Sampled set $S$ with sampling matrix $\SDtens{P}$; weights $\SDtens{W}$; reduced basis $\SDtens{V}$; initial displacement $\SDvect{u}_0$; constant reduced operators $\SDtens{M}^{r}$, $\SDtens{D}^{r}$ and load $\SDvect{f}^{r}_{k+1}$; reduced state $(\SDvect{y}_k,\dot{\SDvect{y}}_k,\ddot{\SDvect{y}}_k)$ and state $\sol_k$; current reduced increment $\Delta\SDvect{y}_{k}^{(\Ii)}$; Newmark parameters $\Nbeta,\Ngamma$}
\KwOut{Reduced Newton residual $\widehat{\SDvect{R}}^{r}_{k+1}$ and Jacobian $\widehat{\SDtens{J}}^{r}_{k+1}$}

\tcp*[l]{--- Kinematics (exact, in the reduced space) ---}
$\ddot{\SDvect{y}}_{k+1}^{(\Ii)}\leftarrow\dfrac{\Delta\SDvect{y}_{k}^{(\Ii)}-\dt\,\dot{\SDvect{y}}_{k}-\dt^{2}\left(\tfrac12-\Nbeta\right)\ddot{\SDvect{y}}_{k}}{\Nbeta\,\dt^{2}}$ \tcp*{Eq.~\eqref{eq:acc_pred_ap}}

\tcp*[l]{--- Nonlinear terms: only the DoFs of $S$ ---}
Reconstruct $\SDvect{u}_{k+1}^{(\Ii)}=\SDvect{u}_0+\SDtens{V}\left(\SDvect{y}_k+\Delta\SDvect{y}_k^{(\Ii)}\right)$ on the DoFs needed to evaluate the rows indexed by $S$ (the selected DoFs and the DoFs coupled to them through the mesh connectivity)\;
\ForEach{$a \in S$}{
    Evaluate $g_{a}$, the $a$-th entry of $\SDvect{g}_{k+1}^{(\Ii)}$ (local integration of $\ctens{\sigma}_{k+1}$, Eq.~\eqref{eq:CR_incr_ap}, restricted to the row $a$)\;
    Evaluate $[\SDtens{K}^{V}_{k+1}]_{a,:}=[\SDtens{K}'_{k+1}]_{a,:}\SDtens{V}$ (row $a$ of the tangent operator times $\SDtens{V}$)\;
}
$\widehat{\SDvect{g}}^{r}_{k+1}\leftarrow\SDtens{V}^{T}\SDtens{P}\,\SDtens{W}\,\SDvect{g}_{S}$ \tcp*{Eq.~\eqref{eq:NECSW_residual}, $\SDvect{g}_{S}=\SDtens{P}^{T}\SDvect{g}_{k+1}^{(\Ii)}\in\mathbb{R}^{n}$}
$\widehat{\SDtens{K}}^{r}_{k+1}\leftarrow\SDtens{V}^{T}\SDtens{P}\,\SDtens{W}\,\SDtens{K}^{V}_{S}$ \tcp*{Eq.~\eqref{eq:NECSW_Jacobian}, $\SDtens{K}^{V}_{S}=\SDtens{P}^{T}\SDtens{K}^{V}_{k+1}\in\mathbb{R}^{n\times\PGDm}$}

\tcp*[l]{--- Assembly of the reduced Newton system ---}
$\widehat{\SDvect{R}}^{r}_{k+1}\leftarrow\SDtens{M}^{r}\,\ddot{\SDvect{y}}_{k+1}^{(\Ii)}+\widehat{\SDvect{g}}^{r}_{k+1}-\SDvect{f}^{r}_{k+1}$\;
$\widehat{\SDtens{J}}^{r}_{k+1}\leftarrow\dfrac{1}{\Nbeta\dt^{2}}\SDtens{M}^{r}+\dfrac{\Ngamma}{\Nbeta\dt}\SDtens{D}^{r}+\widehat{\SDtens{K}}^{r}_{k+1}$\;
\Return $\widehat{\SDvect{R}}^{r}_{k+1}$, $\widehat{\SDtens{J}}^{r}_{k+1}$\;
\end{algorithm}

Once the NECSW operators are obtained, the hyper-reduced Newton solver is summarized in Algorithm~\ref{alg:NECSW_Newton}.

\begin{algorithm}[H]
\caption{Hyper-reduced (NECSW) Newton solver at time step $k+1$.}
\label{alg:NECSW_Newton}
\KwIn{Reduced basis $\SDtens{V}$; reduced state $(\SDvect{y}_k,\dot{\SDvect{y}}_k,\ddot{\SDvect{y}}_k)$ and state $\sol_{k}$; NECSW data $(S,\SDtens{P},\SDtens{W})$; tolerance $\epsilon$}
\KwOut{Converged reduced increment $\Delta\SDvect{y}_{k}$; updated state $\sol_{k+1}$}

$\Ii\leftarrow0$; $\Delta\SDvect{y}_{k}^{(0)}\leftarrow\SDvect{0}$\;
Evaluate $\widehat{\SDvect{R}}^{r}_{k+1}$, $\widehat{\SDtens{J}}^{r}_{k+1}$ via Algorithm~\ref{alg:NECSW_online}\;
\While{$\normi{\widehat{\SDvect{R}}^{r}_{k+1}}_2\geq\epsilon$}{
    Solve $\widehat{\SDtens{J}}^{r}_{k+1}\,\delta\SDvect{y}_{k}^{(\Ii)}=-\widehat{\SDvect{R}}^{r}_{k+1}$ \tcp*{small $\PGDm\times\PGDm$ system}
    $\Delta\SDvect{y}_{k}^{(\Ii+1)}\leftarrow\Delta\SDvect{y}_{k}^{(\Ii)}+\delta\SDvect{y}_{k}^{(\Ii)}$\;
    $\Ii\leftarrow\Ii+1$\;
    Evaluate $\widehat{\SDvect{R}}^{r}_{k+1}$, $\widehat{\SDtens{J}}^{r}_{k+1}$ via Algorithm~\ref{alg:NECSW_online}\;
}
$\SDvect{y}_{k+1}\leftarrow\SDvect{y}_{k}+\Delta\SDvect{y}_{k}^{(\Ii)}$; \ $\SDvect{u}_{k+1}\leftarrow\SDvect{u}_0+\SDtens{V} \p \SDvect{y}_{k+1}$\;
Update $\dot{\SDvect{y}}_{k+1}$, $\ddot{\SDvect{y}}_{k+1}$ with Eqs.~\eqref{eq:incr_1der_ap}--\eqref{eq:incr_2der_ap} (written for the reduced coordinates), and update the history variables (stress, plastic strain, \ldots) of the Gauss points involved in the evaluation of the rows in $S$\;
\Return $\Delta\SDvect{y}_{k}^{(\Ii)}$, $\sol_{k+1}$\;
\end{algorithm}

\subsection{Advantages and motivations of NECSW}

The DoFs sampling is done for a multitude of reasons, below one presents the principal ones.

\begin{itemize}

\item \textbf{Alignment with nodal formulations and simplified offline stage}

In many nonlinear finite element formulations the global operators are naturally expressed in nodal form where every DoF is defined at the nodal level. The NECSW approximation exploits this structure by operating directly on the entries of the global operators.

An important consequence is a significant simplification of the offline training stage. In the classical ECSW formulation, the construction of the snapshot matrix requires isolating element-level contributions to the residual in order to assemble the elemental contributions that define the ECSW training matrix. In practice this requires storing and post-processing element contributions obtained at the quadrature level, assembling them into element operators, and storing these quantities for every snapshot.

In contrast, the NECSW formulation requires directly without treatment the Internal Force vector and Tangent operator matrix. The snapshot matrix can therefore be constructed directly without the need to isolate or store element-level contributions. This substantially simplifies the data generation process during the offline stage, and produce a minimally intrusive approach, very important for its easy  industrial implementation in commercial software.

\item \textbf{Reduced complexity of the sampling operator} 

In classical ECSW the sampling set consists of elements, and selecting a
single element introduces all of the DoFs associated with that element. In contrast, NECSW performs sampling directly at the nodal level, allowing individual DoFs to be selected independently. This
provides a finer spatial resolution of the sampling operator and enables a more flexible representation of localized nonlinear effects. This nodal formulation also admits a more direct physical interpretation,
since the sampling set can be associated with specific DoFs that dominate the energy in the system.

\item \textbf{Compatibility with matrix-free residual evaluations}

A key advantage of the NECSW formulation is its natural compatibility with matrix-free nonlinear solvers. In large-scale nonlinear simulations, both the Internal Force vector and the Tangent Stiffness operator matrix are increasingly evaluated in a matrix-free manner, avoiding the explicit assembly of global and element-level matrices and thereby reducing memory requirements while improving scalability on modern parallel architectures. Since NECSW operates directly on the global operators, it can be incorporated into matrix-free formulations without altering the underlying operator evaluation procedures. This compatibility preserves the benefits of matrix-free implementations while enabling hyper-reduction, making NECSW particularly well suited for large-scale nonlinear problems in which matrix assembly constitutes a major computational and memory bottleneck.

\item \textbf{Compatibility with nodal hyper-reduction and data-driven methods}

Because NECSW operates directly on the global Internal Force and Tangent Stiffness operators, it is naturally compatible with a broad class of nodal sampling and hyper-reduction techniques, including collocation methods, DEIM, Gappy POD, and missing-point estimation approaches. This operator-level formulation enables NECSW to interface directly with methods that approximate or reconstruct information from sampled degrees of freedom, without requiring explicit matrix assembly. It also facilitates integration with data-driven reduced-order modeling strategies in which the operators are approximated or predicted directly from sampled DoFs, making NECSW particularly well suited for scalable nonlinear model reduction frameworks.

\end{itemize}

\section{Numerical Results}\label{sec:Num_results}

\subsection{Three-Dimensional Elastoplasticity Problem}

\newcommand{\Totdofs}{28413}
\newcommand{\NECSWdofs}{387}
\newcommand{\fracdofs}{1.37} 
\newcommand{\NECSWcost}{7.41}
\newcommand{\redcostNFOM}{98.31}
\newcommand{\redcostNROM}{92.8}

To demonstrate the performance and accuracy of the proposed hyper-reduction method, a three-dimensional non-linear elastoplastic continuum benchmark is investigated. 

\begin{figure}[H]
  \centering
  \includegraphics[width=0.9\textwidth]{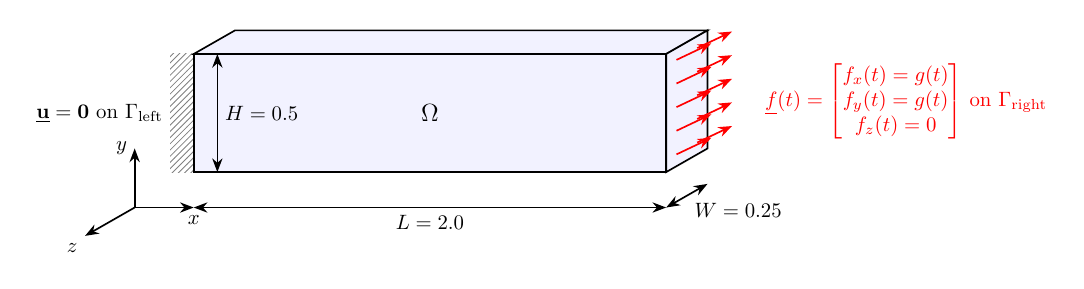}
  \caption{3D reference problem considered.}
  \label{fig:Ref_prob}
\end{figure}

The spatial domain consists of a rectangular beam of length $L = 2.0~\text{m}$, height $H = 0.50~\text{m}$ and width $W = 0.25~\text{m}$, discretized using a structured hexahedral mesh of $30 \times 10 \times 5$ elements with second-order Lagrange vector elements ($Q_2$) for the displacement field $\SDvect{u}$. The material is modeled as isotropic elastoplastic with J2 (von Mises) plasticity and linear isotropic hardening, with density $\rho = 7\,850~\text{kg/m}^3$, Young's modulus $E = 210~\text{GPa}$, Poisson's ratio $\nu = 0.3$, initial yield stress $\sigma_{y_0} = 250~\text{MPa}$ and hardening modulus $H_{iso} = 10~\text{GPa}$. The constitutive response is integrated at the Gauss points (27 per element) using a three-dimensional radial return algorithm with the consistent algorithmic tangent. The structure is fully clamped along its left boundary ($x = 0$), while a time-dependent distributed traction load is applied on the right boundary ($x = L$) in the $x$ and $y$ directions as illustrated in Figure \ref{fig:Ref_prob}, with $f_x(t) = f_y(t) = g(t) = \sigma_0 \sin(2\pi f_0 t)\,r(t)$, where $\sigma_0$ is the amplitude, $f_0$ its central frequency and $r(t) = \min(1, t/(0.05\,T))$ is a linear ramp over the first 5\% of the simulation. The simulation covers a total time of $T = 4.0~\text{s}$ discretized into $N_t = 300$ uniform time steps. The full-order non-linear dynamic discrete system is solved using an incremental Newton--Raphson solver driven by a standard radial-return mapping algorithm. The finite element discretization and mesh management are performed using the FEniCS computing platform \cite{logg2012automated}. While its built-in FEM operator assembly and solution routines are not directly used, FEniCS provides the underlying finite element infrastructure. The nonlinear operators required by the proposed Nodal Energy-Conserving Sampling and Weighting (NECSW) method are handled externally, without direct access to FEniCS's internal FEM operators. The analyses were carried out on a Windows 11 computer with an Intel(R) Core(TM) Ultra 9 275HX CPU @ 3.20 GHz with 64 GB of RAM.

\begin{figure}[H]
  \centering
  \includegraphics[width=0.8\textwidth]{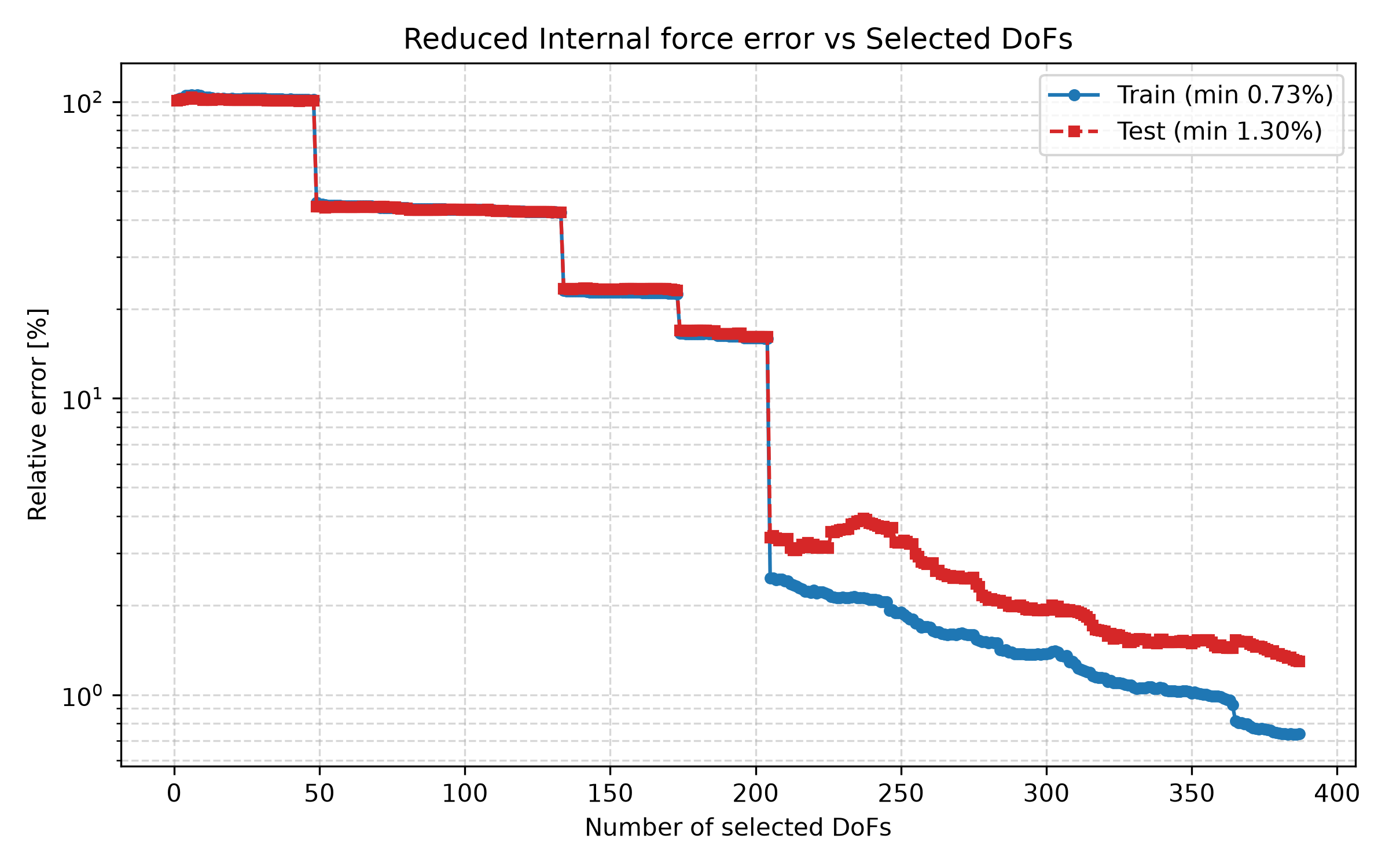}
  \caption{Reduced Internal Force error approximation versus number of selected DoFs.}
  \label{fig:Red_vs_DoFs_Res}
\end{figure}

\begin{figure}[H]
  \centering
  \includegraphics[width=0.8\textwidth]{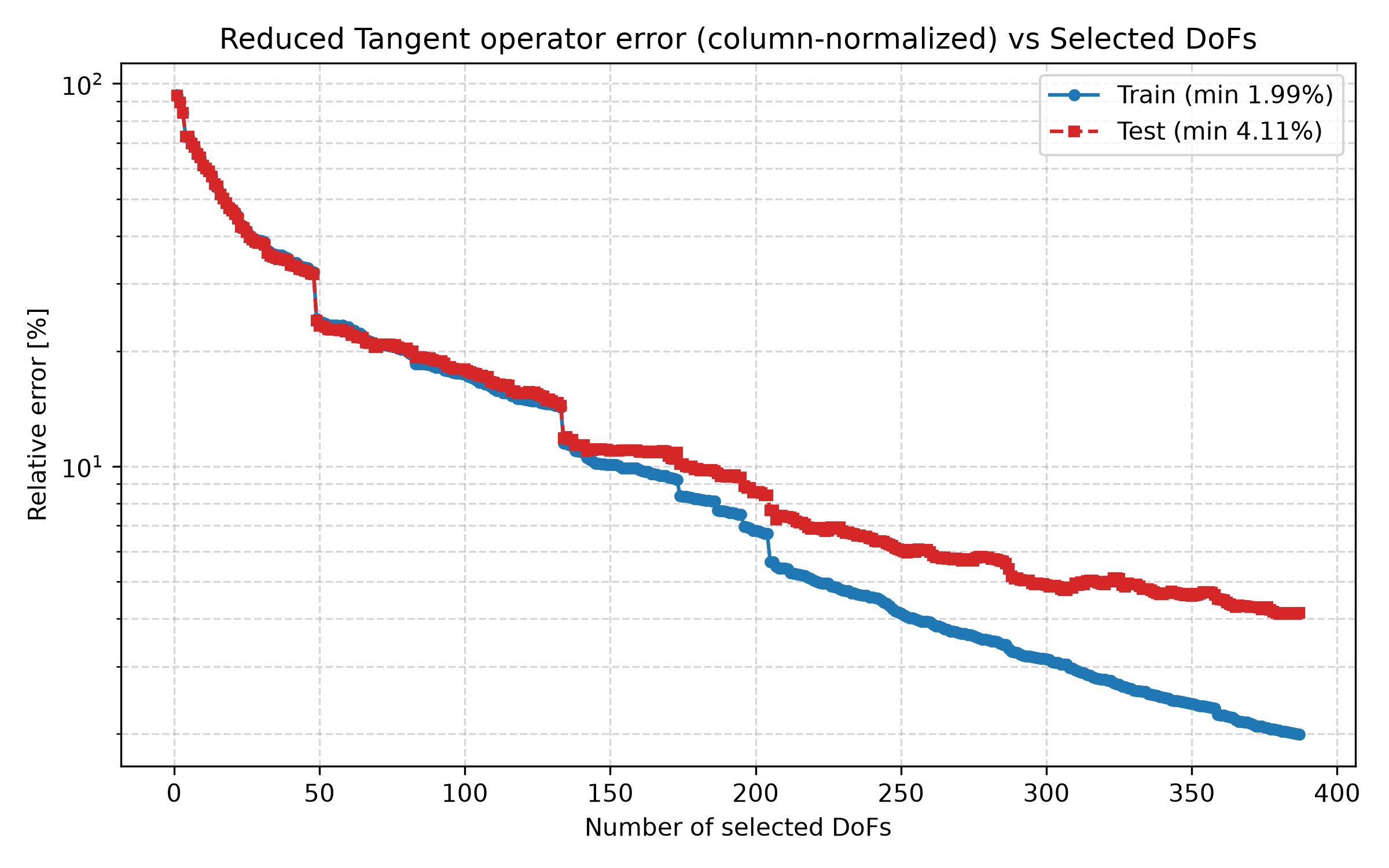}
  \caption{Reduced Tangent operator error approximation versus number of selected DoFs.}
  \label{fig:Red_vs_DoFs_Jac}
\end{figure}

\begin{figure}[H]
  \centering
  \includegraphics[width=0.8\textwidth]{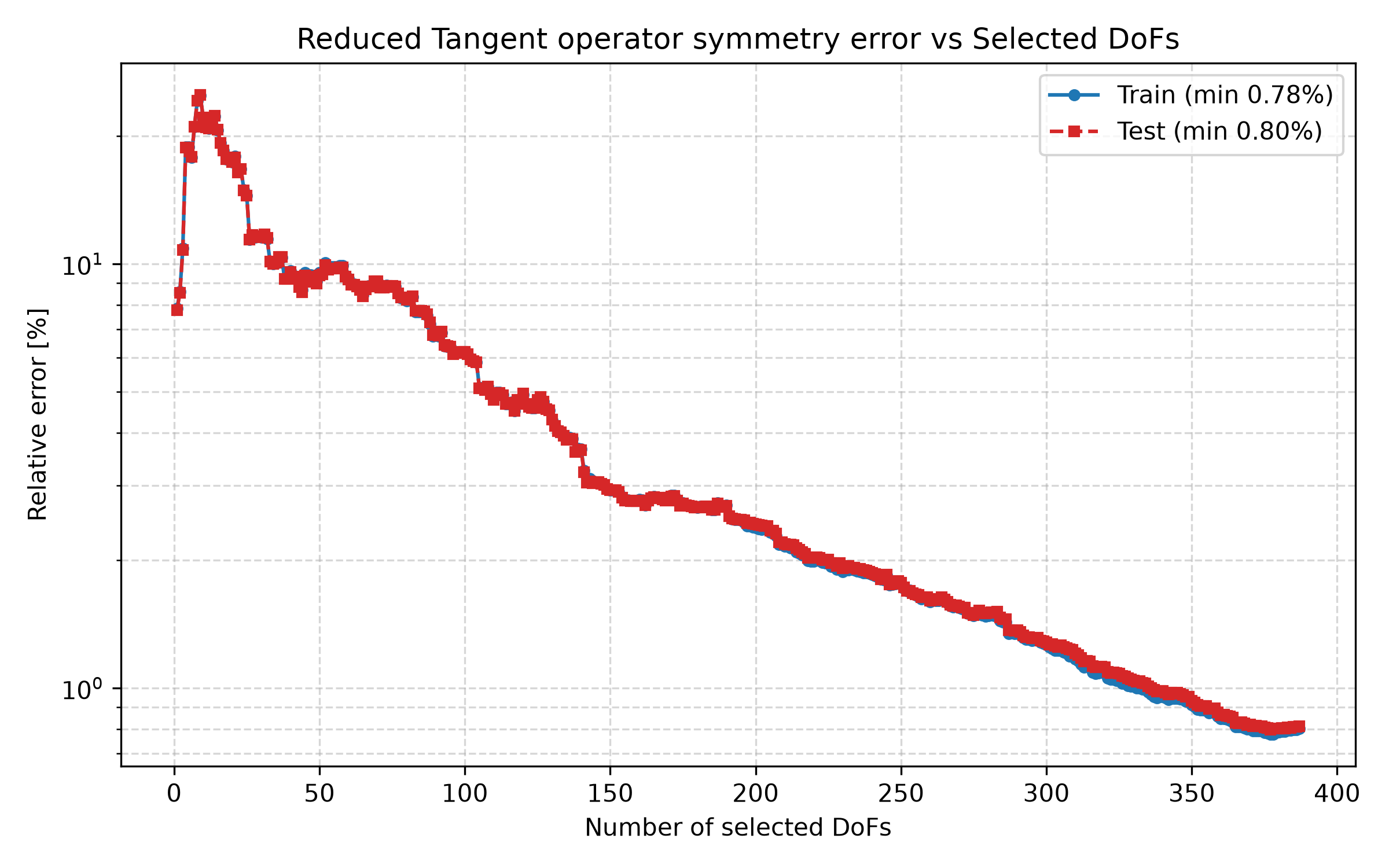}
  \caption{Reduced Tangent operator symmetry error versus number of selected DoFs.}
  \label{fig:Red_vs_DoFs_Jac_symm}
\end{figure}

To construct the hyper-reduction operators of NECSW, the reference problem where solved for different configurations, considering different loading amplitude $\sigma_0$ and frequency $f_0$. Once the representative solutions obtained, they were compressed using the POD, where $\PGDm = 11$ modes were kept. After that, the problems were solved again, but this time using the reduced basis to approximate the solution and saving the Internal Force and Tangent operator. By using this data, we determine the NECSW operators, consisting on the selected DoFs and their corresponding positive weights to correctly approach the reduced Internal Force and Tangent operator, following Section \ref{sec:NECSW}. In this regard, Figures \ref{fig:Red_vs_DoFs_Res} and \ref{fig:Red_vs_DoFs_Jac} show the selected DoFs as a function of the approximation error obtained using NECSW for the Internal Force and Tangent operators, respectively. A tolerance of $2[\%]$ is considered as the stopping criterion for the error reconstruction associated with the reduced Tangent operator. Furthermore, Figure \ref{fig:Red_vs_DoFs_Jac_symm} illustrates the symmetry error of the reduced Tangent operator. All figures present the errors evaluated over both the train and test datasets, with $80[\%]$ of the data allocated to the train set and the remaining $20[\%]$ to the test set.
The reference problem comprises a total of $\Totdofs$ DoFs. NECSW selects only $\NECSWdofs$ DoFs for the approximation of the reduced Internal Force and Tangent operator. This represent just $\fracdofs \ [\%]$ of the total number of DoFs, demonstrating a substantial reduction in the computational complexity. Table \ref{tab:DoFs_reduction} resumes this result.

\begin{table}[htbp]
  \centering
  \caption{Resume of DoFs selected with respect to the total DoFs.}
  \label{tab:DoFs_reduction}
  \vspace{0.2cm}
  \begin{tabular}{|c|c|c|c|}
    \hline
    \textbf{Model Type} & \textbf{Number of DoFs} & \textbf{$[\%]$ of total DoFs} \\ \hline
   \textbf{FOM}  & \Totdofs & 100 $[\%]$ \\ \hline \textbf{NECSW} & \NECSWdofs & \fracdofs $[\%]$ \\ \hline
  \end{tabular}
\end{table}

Table \ref{tab:error_train_test} resumes the errors done in the training and test data, for the reconstruction of the Internal Force, Tangent operator and the symmetric error.

\begin{table}[htbp]
    \centering
    \caption{Training and test errors for the reduced internal force and tangent operators, including the symmetry error of the reduced tangent operator.}
    \label{tab:error_train_test}
    \vspace{0.1cm}
    \small
    \setlength{\tabcolsep}{4pt}
    \renewcommand{\arraystretch}{0.9}
    \begin{tabular}{|c|c|c|c|}
        \hline
        \textbf{Set} & \textbf{Red. force (\%)} & \textbf{Red. tangent (\%)} & \textbf{Symm. error (\%)} \\ \hline
        Train & 0.74 & 1.99 & 0.80 \\ \hline
        Test  & 1.29 & 4.13 & 0.81 \\ \hline
    \end{tabular}
\end{table}

\begin{figure}[H]
  \centering
  \includegraphics[width=0.7\textwidth]{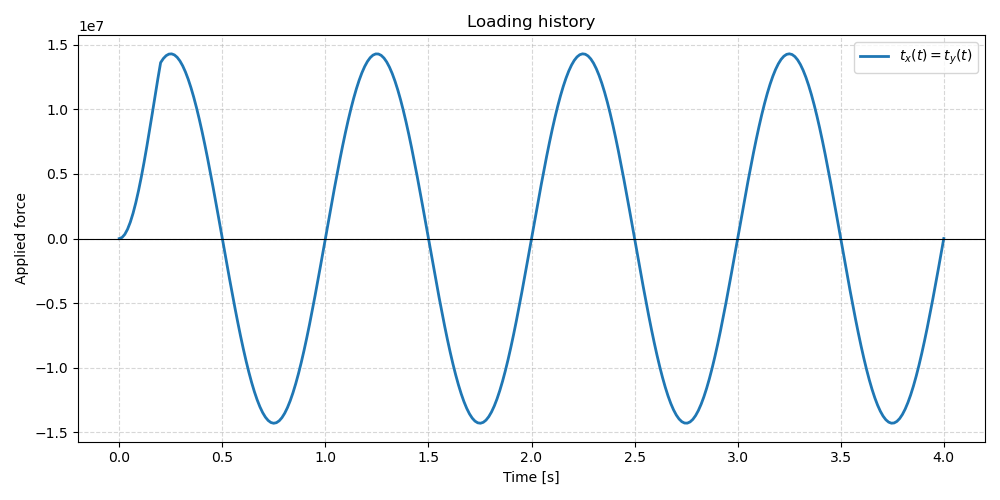}
  \caption{Excitation loading function considered ($g(t)$).}
  \label{fig:load_excitation}
\end{figure}

Now, to evaluate the speedup of the proposed hyper-reduction technique, we considers the same 3D solid but with a time evolution of the loading $f(t)$ as shown in Figure \ref{fig:load_excitation}.
given by the following formula:
\begin{equation}
f_x(t) = f_y(t) = g(t) = \sigma_0 \sin(2\pi f_0 t)\,r(t)
\end{equation}
with $f_0 = 1$ and $\sigma_0 = 50/3.5 \approx 14.28~\text{MPa}$.

Under this configuration, Table \ref{tab:speedup_models} summarizes the time reduction and speedup factors with respect to the full-order model (FOM) obtained with the POD-ROM solver and with the hyper-reduced model using NECSW (HROM).

\begin{table}[htbp]
    \centering
    \caption{Solve time, time reduction and speedup factor of the POD-ROM and the hyper-reduced model (HROM) with respect to the FOM.}
    \label{tab:speedup_models}
    \vspace{0.2cm}
    \begin{tabular}{|c|c|c|c|}
        \hline
        \textbf{Model} & \textbf{Time (s)} & \textbf{Reduction (\%)} & \textbf{Speedup ($\times$)} \\ \hline
        FOM     & 440    & --    & --   \\ \hline
        POD-ROM & 104.61 & 76.22 & 4.2  \\ \hline
        HROM    & 7.41   & 98.31 & 59.4 \\ \hline
    \end{tabular}
\end{table}

\begin{figure}[H]
  \centering
  \includegraphics[width=0.8\textwidth]{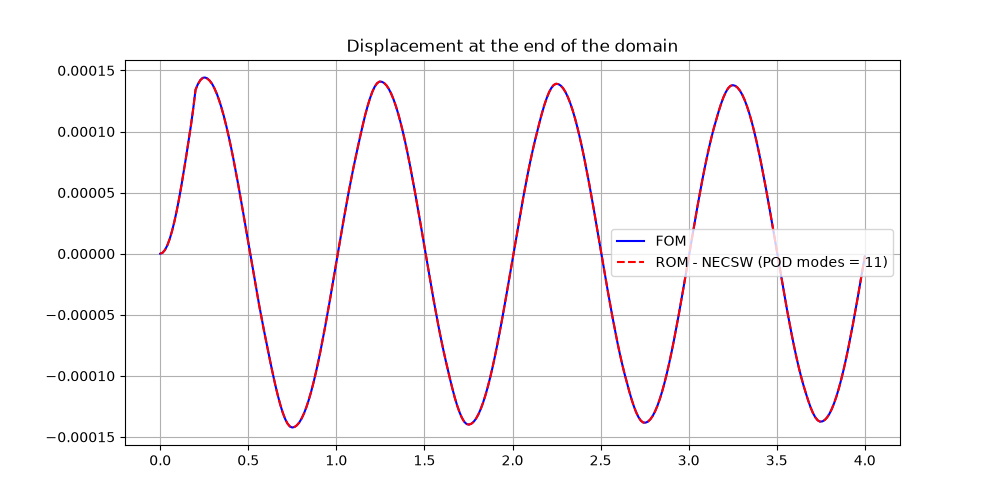}
  \caption{Displacement at the most sensitive point in space.}
  \label{fig:Disp_ROM_vs_HROM}
\end{figure}

Figure \ref{fig:Disp_ROM_vs_HROM} shows the displacement between the prediction of the ROM model and the HROM on the most sensitive point in space.

\begin{figure}[H]
  \centering
  \includegraphics[width=0.5\textwidth]{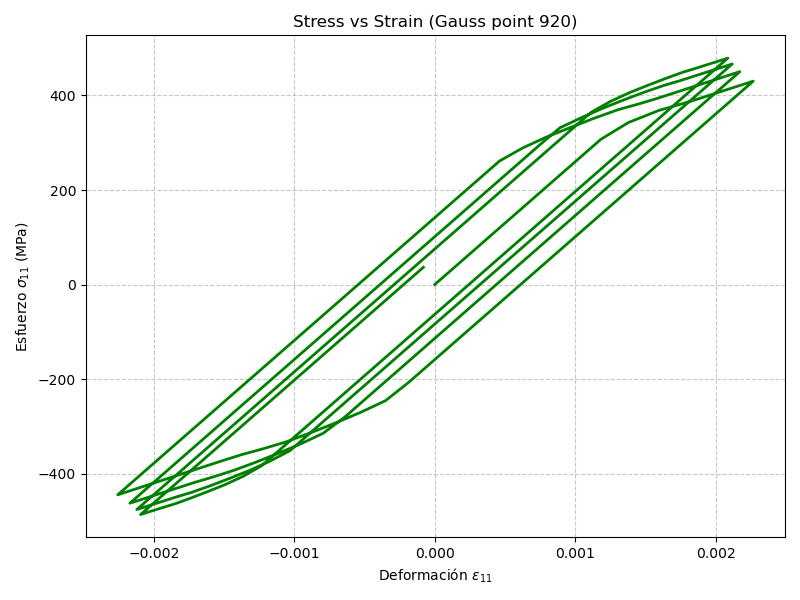}
  \caption{Stress $\sigma_{xx}$ versus strain $\eps_{xx}$ curve on the most solicited Gauss point.}
  \label{fig:stress_vs_strain}
\end{figure}

\begin{figure}[H]
  \centering
  \includegraphics[width=0.8\textwidth]{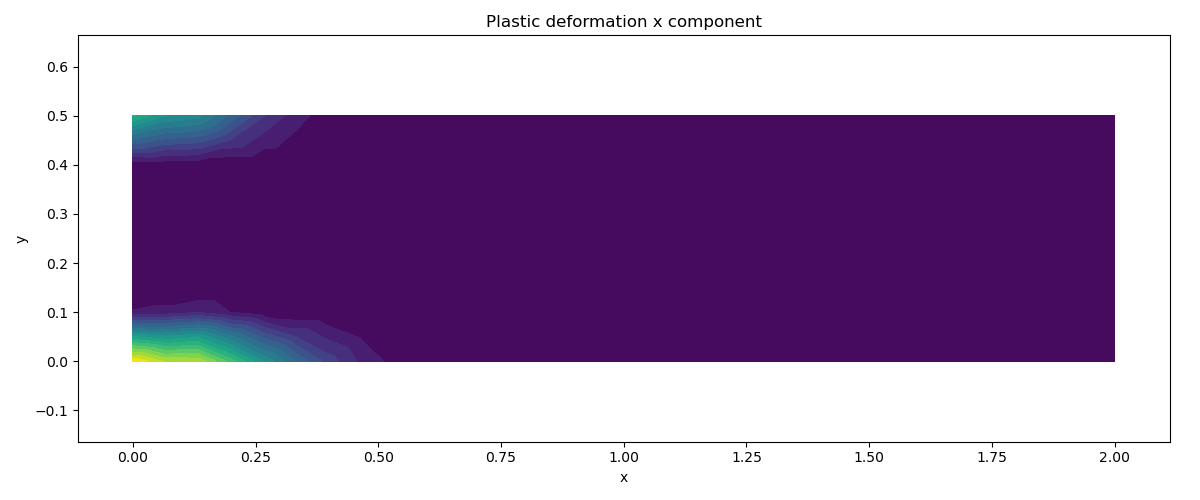}
  \caption{Cross section view ($z=0.125$) of plastic deformation $\eps_{xx}$ at last time step.}
  \label{fig:Plastic_def_xx}
\end{figure}

\begin{figure}[H]
  \centering
  \includegraphics[width=\textwidth]{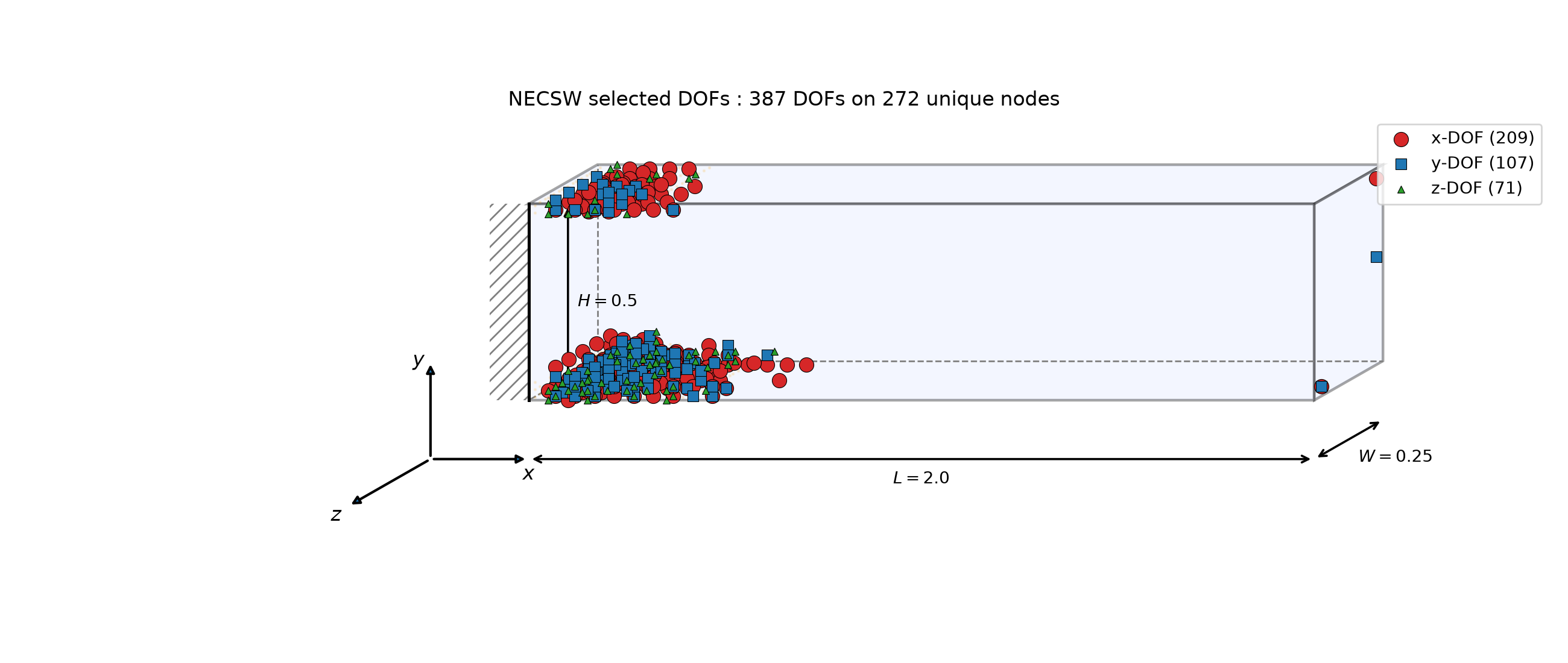}
  \caption{NECSW selected DoFs for the approximation of the reduced Internal force as well as Tangent operator.}
  \label{fig:DoFs_Red_Res}
\end{figure}

In addition, the stress $\sigma_{xx}$ versus strain $\eps_{xx}$ curve on the most solicited Gauss point is illustrated in Figure \ref{fig:stress_vs_strain}.
A field of the plastic deformation $\eps_{xx}(\vect{x},t)$ can be see in Figure \ref{fig:Plastic_def_xx}. 
Figure \ref{fig:DoFs_Red_Res} illustrate the selected DoFs obtained to approximate the reduced Internal Force and Tangent operator.
One can see that the selected DoFs are located where the plastic deformation mostly appears. Furthermore, the majority of the selected DoFs correspond to displacement in the (x)-direction, which is consistent with the fact that the highest stress component is associated with this direction.

\subsection{Discussion of results}
\label{sec:discussion}

The numerical results reported above allow the performance of NECSW to be assessed along three complementary axes: (i) the sparsity of the hyper-reduced quadrature rule, (ii) the computational speedup it delivers, and (iii) the accuracy and physical consistency of the resulting hyper-reduced solution. Each of these is discussed in turn below.

\textbf{Sparsity of the sampling rule}:

Table \ref{tab:DoFs_reduction} shows that, out of the $N = \Totdofs$ DoFs of the full-order model, NECSW retains only $n = \NECSWdofs$ DoFs ($\fracdofs \,\%$ of $N$) to reconstruct the reduced Internal force and reduced Tangent operator, both within the $2\,\%$ error-reconstruction target set for the offline training (for the approximation of the reduced Tangent operator). This confirms the central hypothesis motivating NECSW: because classical ECSW must select an entire element, it is structurally unable to exploit sparsity below the element level. NECSW removes this constraint by sampling directly at the DoF level, and the fact that fewer than $2\,\%$ of the DoFs are sufficient to reconstruct both nonlinear operators indicates that the energy content is highly concentrated on a small, localized subset of the mesh, consistent with the confined nature of the plastic zone in this benchmark. The rapid decay of the reconstruction error with the number of retained DoFs observed in Figures \ref{fig:Red_vs_DoFs_Res} and \ref{fig:Red_vs_DoFs_Jac} further indicates that the greedy NNLS selection converges quickly onto a small set of dominant contributions, rather than requiring a slow, near-linear accumulation of DoFs to reach the target accuracy.

\textbf{Computational speedup}:

Table \ref{tab:speedup_models} shows that replacing the full assembly of the POD-projected operators with the NECSW-based evaluation reduces the online solve time from $104.61\,\text{s}$ to $7.41\,\text{s}$, i.e.\ a $93\,\%$ reduction in wall-clock time, corresponding to an effective speedup factor of approximately $14\times$ with respect to the (already reduced) POD-ROM solver. This speedup factor corresponds to $59\times$ with respect to the FOM.

This result is significant because it confirms that, for this class of problems, the bottleneck of a projection-based ROM is not the solution of the small $m \times m$ reduced linear system (Eq.~\eqref{eq:discr_eq_red}) but rather the repeated full-order evaluation and assembly of the nonlinear Internal force and Tangent operator at every Newton iteration exactly the cost that NECSW is designed to remove. Since the online cost of Algorithm \ref{alg:NECSW_online} scales with $n$ rather than with $N$, and since $n \ll N$ in this example, the observed speedup is consistent with the DoF-reduction ratios reported in Table \ref{tab:DoFs_reduction}: the online evaluation cost is effectively governed by the $\fracdofs\,\%$ of the original DoFs, plus the fixed (and comparatively negligible) cost of solving the $m \times m$ reduced system at each Newton iteration.

\textbf{Accuracy and physical consistency of the hyper-reduced solution}:

The comparison between the ROM and the HROM predictions at the most sensitive point of the structure (Figure \ref{fig:Disp_ROM_vs_HROM}) and the stress-strain response at the most solicited Gauss point (Figure \ref{fig:stress_vs_strain}) show that the hyper-reduced solver reproduces the reference nonlinear response of the POD-ROM despite evaluating only a small fraction of the DoFs. In particular, the ability of NECSW to track the loading and unloading branches of the elastoplastic stress-strain curve indicates that the sparse quadrature rule is not merely accurate in an averaged, global sense, but is capable of capturing the path-dependent, history-driven nature of the $J_2$ plasticity model at the specific location where nonlinearity is most active. This is a direct consequence of the fact that the NECSW weights are trained on snapshots collected while the reduced model traverses representative loading histories (Section \ref{sec:NECSW}), so that the selected DoFs and their weights are representative of the regimes elastic, plastic loading, and elastic unloading, actually visited by the solution.

The spatial distribution of the selected DoFs, overlaid on the plastic strain field in Figure \ref{fig:DoFs_Red_Res}, provides a physically interpretable confirmation of this behavior: the sampled nodes concentrate in the region of highest plastic strain, i.e.\ where the material response departs most strongly from linear elasticity and where the Internal force and Tangent operator carry the largest and most rate-dependent energy content. This is precisely the outcome one expects from an energy-conserving quadrature rule built on nonlinear snapshots, and it corroborates the physical interpretation of NECSW discussed in Section \ref{sec:NECSW}: unlike a purely data-driven interpolation point selection (e.g. DEIM), the NECSW selection retains a direct link to the region of the structure that dominates the nonlinear energy balance.

\textbf{Overall assessment}:

Taken together, these results support the central claim of this paper: sampling at the DoF level, rather than at the element level, allows NECSW to (i) remain within a prescribed, a priori controllable error target, (ii) delivering a substantial $59\times$ and $14\times$ speedup factor with respect to the FOM and ROM respectively, and (iii) preserving the physical fidelity of the nonlinear elastoplastic response at the location where it matters most.

\section{Conclusions and Perspectives}\label{sec:conclusions}

The present work proposed a hyper-reduced technique, called Nodal Energy Conserving Sampling and Weighting (NECSW). The core idea was to perform an ECSW-like hyper-reduction cubature procedure that selects \emph{reduced degrees of freedom (DoFs)} rather than finite element mesh elements. 

This strategy enables a minimally intrusive implementation of ECSW in solvers. Furthermore, the proposed nodal-based hyper-reduced formulation is built in a way it preserves a \emph{Lagrangian Structure} in a weak sense.

Within this framework, the reduced tangent and internal force operators were efficiently hyper-reduced while maintaining high approximation accuracy. Consequently, the proposed method improved numerical stability and achieved significant computational speedups when solving nonlinear problems, with speedup factors of $59\times$ and $14\times$ relative to the FOM and ROM, respectively.

As perspectives, future work will focus on applying NECSW to a broader range of applications to comprehensively evaluate its performance. Additionally, novel approaches for weight optimization and DoF selection will be explored to drastically reduce cardinality, thereby maximizing the computational efficiency of nonlinear solvers. Finally, new approaches to speedup the hyper-reduced operators will be explored as presented in \cite{chapman2017accelerated}.

\bibliographystyle{unsrt}

\bibliography{sample}

\end{document}